\documentclass[AMS,STIX1COL]{WileyNJD-v2}

\articletype{Original Article}

\received{26 April 2016}
\revised{6 June 2016}
\accepted{6 June 2016}

\begin{document}

\title{Variational quantum algorithms for charge diffusion through multi-layered electrolyzer membranes}

\author[1]{Timur Gubaev*}

\author[2]{Gabriele Eichfelder}

\author[3]{Christian Dreßler}

\author[1]{Jörg Schumacher}

\authormark{GUBAEV \textsc{et al}}

\address[1]{\orgdiv{Institute of Thermodynamics and Fluid Mechanics}, \orgname{Technische Universit\"at Ilmenau}, \orgaddress{\state{Ilmenau}, \country{Germany}}}

\address[2]{\orgdiv{Institute of Mathematics}, \orgname{Technische Universit\"at Ilmenau}, \orgaddress{\state{Ilmenau}, \country{Germany}}}

\address[3]{\orgdiv{Institute of Physics}, \orgname{Technische Universit\"at Ilmenau}, \orgaddress{\state{Ilmenau}, \country{Germany}}}

\corres{*Timur Gubaev, Institute of Thermodynamics and Fluid Mechanics, Ilmenau, Germany. \email{timur.gubaev@tu-ilmenau.de}}

%\presentaddress{This is sample for present address text this is sample for present address text}

\abstract[Summary]{We present a hybrid quantum-classical variational algorithm that solves a one-dimensional ion diffusion problem with a diffusion constant that depends nonlinearly on the water concentration. This process is relevant for the exchange of hydroxide ions across a three-layer membrane in alkaline electrolyzers, where the ion concentration determines the chemical stability for longer time periods. We use $8$ to $32$ grid points across the membrane which are, respectively, resolved by $n = 3$ to $5$ data qubits for ideal state-vector and shot-based quantum simulations using the Qiskit software. We demonstrate the applicability of the variational algorithm to a problem with nontrivial boundary conditions and a practically realistic water concentration-dependence of the diffusion constant. This class of membrane transport problems allows an incremental increase of the physical complexity to explore the possibilities and limitations of variational quantum computing. We introduce cardinality-constrained optimization as a potential tool for the optimization of the architecture of the parameterized quantum circuits and demonstrate its applicability using a heuristic algorithm.}

\keywords{Quantum computing, anion exchange membrane, mesh adaptive direct search, cardinality-constrained optimization}

\JELinfo{
Q42, % Alternative Energy Sources
C61, %	Optimization Techniques; Programming Models; Dynamic Analysis
C63  %Computational Techniques; Simulation Modeling,
}

\MSC{
81P68, % Quantum Computation
76R50, % Diffusion
90C30, %Nonlinear programming
90C59  % Approximation methods and heuristics
}

\jnlcitation{\cname{%
\author{T. Gubaev},
\author{G. Eichfelder},
\author{C. Dreßler}, and
\author{J. Schumacher}} (\cyear{2026}),
\ctitle{Variational quantum algorithms for charge diffusion through multi-layered electrolyzer membranes}, \cjournal{}, \cvol{}.}

\maketitle

%\footnotetext{\textbf{Abbreviations:} ANA, anti-nuclear antibodies; APC, antigen-presenting cells; IRF, interferon regulatory factor}

\section{Introduction}
Electrolyzers and fuel cells are a central component for enabling the transformation to a green economy, which use electricity, e.g. from renewable energy technology, to split water into oxygen and hydrogen -- a clean fuel and carrier of energy \cite{Yan2020,Elshafie2023}. Membranes and diaphragms are key components of alkaline electrolyzers, where they separate the anode and cathode compartments while allowing ionic transport. Conventional alkaline water electrolysis (AWE) employs porous diaphragms such as Zirfon (ZrO$_2$--polysulfone), valued for their mechanical stability, chemical durability, and low area resistance ($\sim$0.1~$\Omega$\,cm$^2$ at 80~$^\circ$C in 30~wt\% KOH)~\cite{Lee2020}. However, their relatively high gas crossover, especially under pressure gradients between cathode and anode, limits efficiency and safety in pressurized operation~\cite{Schalenbach2016,Brauns2021}. In contrast, anion exchange membranes (AEMs) offer low H$_2$/O$_2$ crossover and enable differential pressure operation~\cite{Delp2025,Du2022}, but suffer from limited mechanical robustness and higher cost. Recent reviews highlight the potential of hybrid or graded separators that combine the dense, selective character of AEMs with the mechanical stability of porous supports (multi-layered AEM)~\cite{Henkensmeier2024,Sugawara2023}. Such configurations will be studied in the following.

Solving problems arising in classical physics using quantum algorithms \cite{Nielsen2010,Preskill2018} is an active research field, which explores the capabilities of quantum computers to study classical dynamics often formulated as partial differential equations (PDEs), such as in fluid mechanics \cite{Bharadwaj2020,Succi2023,Tennie2025}. One class of algorithms to investigate classical dynamical systems describing transport processes is the class of variational quantum algorithms (VQAs). To solve the underlying differential equations, VQAs reformulate them as an optimization problem and solve it in a hybrid classical-quantum manner \cite{Cerezo2021}. On the one hand, this provides a direct access to nonlinear PDEs and does not require Carleman linearizations \cite{Liu2021} or homotopy methods \cite{Bharadwaj2025}. On the other hand, the classical optimization in VQAs prevents rigorous complexity estimates due to barren plateaus in the high-dimensional parameter space of the cost function \cite{Holmes2022}. 

The most straightforward and often used examples of applications are linear one-dimensional advection-diffusion equations for simple transport problems \cite{Demirdjian2022,Leong2022,Leong2023,Jaksch2023,Ingelmann2024,bengoechea2025towards}. The framework was extended from frequently used periodic \cite{Ingelmann2024} to Dirichlet and Neumann boundary conditions in ref. \cite{over2025boundary}. Furthermore, linear heat equations in one and two dimensions were considered by VQAs in refs. \cite{Guseynov2023,Liu2023}. VQA applications to nonlinear partial differential equations include steady \cite{Lubasch2020} and time-dependent \cite{Koecher2025} one-dimensional nonlinear Schrödinger equations, as well as the one-dimensional Burgers' equation \cite{Lubasch2020,Pool2022,Pool2024}. In refs. \cite{Pool2022,Pool2024} an alternative Feynman-Kitaev algorithm is used which orders spatial and temporal qubits in one register and thus avoids time stepping. 

While VQAs demonstrate potential applicability to a variety of problem classes, it remains an open question whether they can be applied to real-life problems arising in engineering research domains, for example, renewable energy. This motivates the present study, in which we examine whether quantum algorithms, such as VQAs can be applied to such problems, particularly transport processes in electrolyzer membranes. Of particular interest is not only whether the physical model can be simulated using ideal state-vector simulations, but also whether it can be simulated in the presence of shot noise and whether the required number of shots is practically feasible. The present study extends the previous work of Gubaev et al. \cite{Gubaev2026} in several ways. There we investigated a two-layer AEM system with a discontinuous, piecewise-constant (and thus space-dependent) diffusion coefficient $D(x)$ as shown in Fig. \ref{fig:aem_problem}(a).  First, the present system is of more complex geometry consisting of three layers as shown in Fig. \ref{fig:aem_problem}(b). Secondly, the hydroxide-ion diffusivity depends nonlinearly on the water concentration in the membrane which adds complexity to the underlying physical system. Third, we will discuss aspects of the classical optimization in connection to both problems. Finally, we investigate the optimization of generic hardware-efficient ansatz (HEA) circuits by extending the VQA optimization problem to include cardinality constraints.

To this end, the transport of the negatively charged anions (OH$^{-}$) across the membrane is macroscopically modeled as a migration process with a water concentration-dependent diffusion constant, see e.g. \cite{Marino2018}. The numerical modeling of these transport processes is established by a broad spectrum of methods ranging from microscopic molecular dynamics (MD) models \cite{zelovich2019,chen2016, otmi2024} to primarily one- and two-dimensional diffusion processes with or without additional drift terms, which are for example caused by electrical fields \cite{Bard2001}. While the microscopic models describe the short-term processes, the macroscopic diffusion provides insights on the longer-term behavior. Particularly, one-dimensional transport equations can be solved these days by quantum computing method using a small number of qubits.

\section{Classical framework}
\subsection{Problem description}
\begin{figure}
    \centering
    \includegraphics[width=0.95\textwidth]{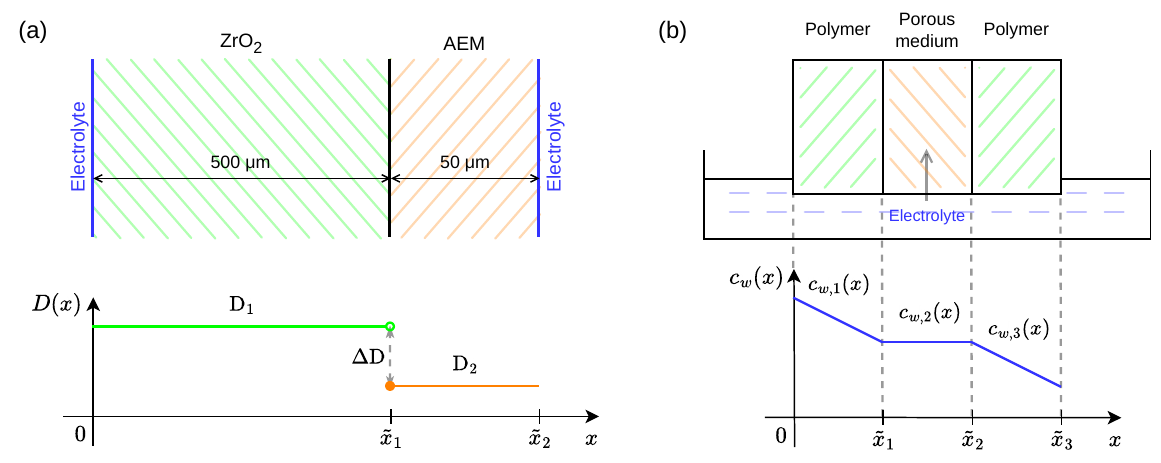}
    \caption{Sketch of the anion-exchange membrane configurations (AEM). (a) Model 1: The 2-layer AEM electrolysis system. The layer $\text{Zr}\text{O}_2$ refers to Zirfon, a composite material consisting of $\text{Zr}\text{O}_2$ embedded in a polysulfone matrix. It serves as a stabilizer. (b) Model 2: The 3-layer AEM electrolysis system, where the hydroxide-ion diffusivity depends on the water concentration in the membrane.}
    \label{fig:aem_problem}
\end{figure}

\begin{figure}[h]
    \centering
    \includegraphics[width=0.71\textwidth]{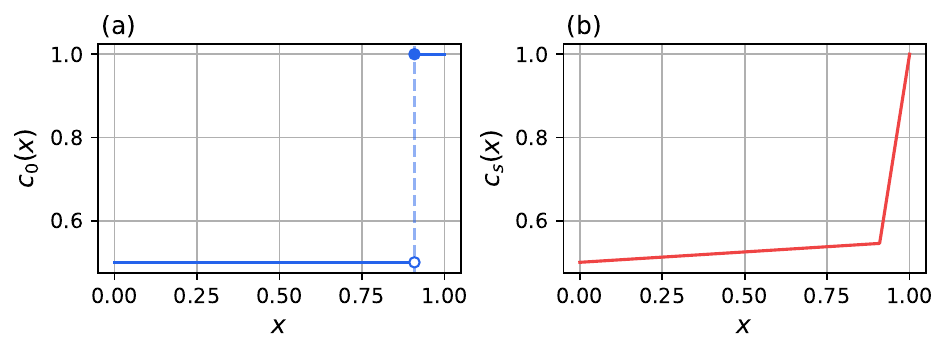}
    \caption{Initial condition and the steady-state solution of Model 1. (a) Piecewise-constant initial condition $c_0(x)$. (b) The steady-state solution for $D_1 = 1$ and $D_2 = 0.01$.}
    \label{fig:steady_state_solution_2025}
\end{figure}

In the following, we will briefly describe the model equations and boundary conditions to set the stage. Our previous work \cite{Gubaev2026}, which we will term Model 1 for the rest of the manuscript, considered hydroxide-ion transport across a two-layer anion exchange membrane, with each layer characterized by its own diffusion coefficient, see Fig.~\ref{fig:aem_problem}(a).
The problem can therefore be formulated as a diffusion PDE with a discontinuous, piecewise-constant, space-dependent diffusion coefficient $D = D(x)$, given by
\begin{equation*}
    %\label{eq:pde_previous}
    \frac{\partial c}{\partial t} = \frac{\partial}{\partial x}\left(D(x)\frac{\partial c}{\partial x}\right)\,,
\end{equation*}
subject to Dirichlet boundary conditions
\begin{equation*}
    %\label{eq:pde_previous}
    c(\tilde x_0, t) = c_0\ \quad\text{and}\quad c(\tilde x_m, t) = c_m\,.
\end{equation*}
Because of the discontinuity at the interface between the two membrane layers, the methodology required a specialized state-preparation algorithm. Moreover, the inhomogeneous Dirichlet boundary conditions required a corresponding boundary treatment \cite{over2025boundary}. Figure \ref{fig:steady_state_solution_2025} shows the initial condition and the steady-state solution of Model 1 with $D_1 = 1$ and $D_2 = 0.01$.

The focus of this work is on a physical extension of the previous setup to a three-layer membrane depicted in Fig.~\ref{fig:aem_problem}(b). We term this Model 2. Moreover, whereas the diffusion coefficient $D$ in the previous work was merely space-dependent, it now depends nonlinearly on the water concentration $c_w(x)$ within the membrane. The partial differential equation that has to be solved now is given by
\begin{equation}
    \label{eq:pde}
    \frac{\partial c}{\partial t} = \frac{\partial}{\partial x}\left(D(c_w(x))\frac{\partial c}{\partial x}\right)\,,
\end{equation}
subject to Neumann boundary conditions
\begin{equation}
    \label{eq:pde_bc}
    D(c_w(\tilde x_0))\frac{\partial c}{\partial x}\bigg\vert_{x = \tilde{x}_0} = \beta_0\,, \quad D(c_w(\tilde x_m))\frac{\partial c}{\partial x}\bigg\vert_{x = \tilde{x}_m} = \beta_L\,, \quad \beta_0 = \beta_L = -\beta\,,
\end{equation}
and an initial condition
\begin{equation*}
    %\label{eq:pde_ic}
    c(x, 0) = c_0(x)\,.
\end{equation*}
The steady water concentration $c_w(x)$ is a piecewise-linear function
\begin{equation*}
    %\label{eq:c_w}
    c_w(x) = c_{w,j}(x)\,,\quad \tilde{x}_{j - 1} \leq x < \tilde{x}_j\,,\quad j = 1, \dots, m\,,
\end{equation*}
\begin{equation}
    \label{eq:c_wj}
    c_{w,j}(x) = a_{w,j}x + b_{w,j}\,.
\end{equation}
The concentration-dependent diffusion coefficient $D(c)$ is a quadratic function
\begin{equation}
    \label{eq:D}
    D(c) = a_{D,2}c^2 + a_{D,1}c + a_{D,0}
\end{equation}
with a positive discriminant $\Delta$, and distinct roots $r_1$ and $r_2$. The coefficients in Eqs.~\eqref{eq:c_wj} and \eqref{eq:D} are reported in Table~\ref{tab:coefficients}.
\begin{table*}
    \centering
    \caption{Coefficients of the water concentration profile $c_w(x)$ and water concentration-dependent diffusivity $D(c_w)$.}
    \label{tab:coefficients}
    \begin{tabular}{lll}
        \hline\hline
        $a_{D,0} = -0.291$ & $a_{D,1} = 2.398$ & $a_{D,2} = -1.107$ \\
        $a_{w,1} = -1.200$ & $a_{w,2} = 0.000$ & $a_{w,3} = -1.200$ \\
        $b_{w,1} = \phantom{+}1.000$ & $b_{w,2} = 0.600$ & $b_{w,3} = \phantom{+}1.400$ \\
        \hline\hline
    \end{tabular}
\end{table*}

\begin{figure}
    \centering
    \includegraphics[width=.95\textwidth]{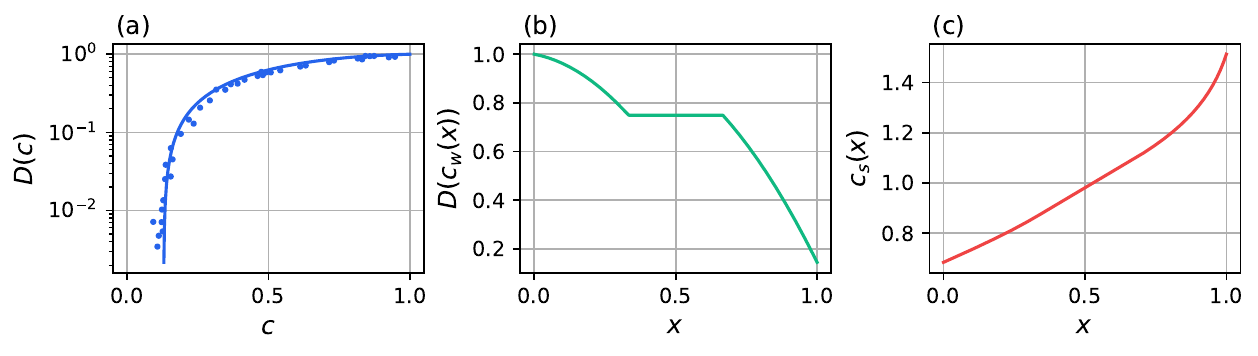}
    \caption{Diffusivity and the steady-state solution of Model 2. (a) Recorded values of the $\text{OH}^-$ diffusion coefficient versus water concentration \cite{Marino2018} and its polynomial fit $D(c)$ from Eq.~\eqref{eq:D}. (b) The space-dependent diffusion coefficient $D(c_w(x))$. (c) The steady-state solution for $\beta = -0.5$.}
    \label{fig:steady_state_solution}
\end{figure}

Figure \ref{fig:steady_state_solution} shows the water concentration-dependent diffusion coefficient, the space-dependent diffusion coefficient and the steady-state solution for $\beta = -0.5$ of Model 2. The quadratic diffusion coefficient $D(c)$ was fitted to the experimental data from \cite{Marino2018} using the method of least squares. As can be seen in Fig.~\ref{fig:steady_state_solution}(a), the quadratic function provides a good approximation of the experimental data of a real membrane configuration.

\subsection{Physical setting of Model 2}

The three-layer configuration of Model 2 is motivated by the capillary-fed electrolysis (CFE) cell introduced by Hodges et al.~\cite{hodges2022}. In this concept, the electrolyte is drawn from a reservoir below the cell into a porous inter-electrode separator by capillary forces and supplies water to the hydrogen- and oxygen-evolving electrodes along this separator. Because the electrodes face gas-filled chambers rather than a bulk liquid, the gases are released without bubble formation. This leads to very high energy efficiencies~\cite{hodges2022}. However, the microporous separator used in the original design is not gas-tight, and, as a consequence, the cell cannot be operated with a pressure difference between the cathode and anode compartments.

A possible extension of the CFE concept, which we take as the physical setting of Model 2, is to cover the porous separator on both sides with a thin anion exchange membrane (AEM), see Fig.~\ref{fig:aem_problem}(b). The dense AEMs make the separator stack gas-tight and thus allow operation under a pressure gradient.

This setting determines the model ingredients as follows. (i) Since the porous layer is continuously replenished by capillary uptake, its water content is taken as spatially constant, $c_w(x) = b_{w,2}$ for $\tilde{x}_1 \le x < \tilde{x}_2$. (ii) At the cathode, water is consumed and hydroxide ions are produced ($2\,\mathrm{H_2O} + 2e^- \rightarrow \mathrm{H_2} + 2\,\mathrm{OH^-}$), whereas at the anode hydroxide ions are consumed and water is produced ($2\,\mathrm{OH^-} \rightarrow \tfrac{1}{2}\mathrm{O_2} + \mathrm{H_2O} + 2e^-$). The water content therefore varies across the two AEM layers, decreasing towards one electrode and increasing towards the other, which is modeled by the piecewise-linear profile \eqref{eq:c_wj}. With the coefficients in Table~\ref{tab:coefficients} and continuity of $c_w(x)$, the interfaces are located at $\tilde{x}_1 = 1/3$ and $\tilde{x}_2 = 2/3$ for a domain of unit length. (iii) Under steady-state operation, the hydroxide-ion production rate at one electrode equals that at the other. This leads to conservation of $\mathrm{OH^-}$ without exchange with the reservoir, as described by the Neumann boundary conditions \eqref{eq:pde_bc}, which impose equal fluxes at both ends. (iv) The water-content dependence of the hydroxide diffusivity is taken from experimental data for a model AEM~\cite{Marino2018}, see Fig.~\ref{fig:steady_state_solution}(a). Alternatively, this input can be obtained from atomistic simulations: molecular dynamics with machine-learned interatomic potentials yields hydroxide and water diffusion coefficients of a commercial AEM over a wide range of hydration levels~\cite{Haenseroth2026}. This makes it possible to tailor continuum models, such as the present one, to specific membrane chemistry and operate at conditions without extensive experimental characterization.

The present model is intended as a physically motivated test case for the
variational quantum algorithm rather than a quantitative description of a
specific device. In particular, (a) the water profile $c_w(x)$ is prescribed
and stationary rather than obtained from a coupled water-transport equation;
(b) $c_w(x)$ is an illustrative profile, and the assignment of its wet and dry
ends to the anode and cathode is not matched to the electrode reactions
described above; (c) the same relation $D(c_w)$ is applied in all three
layers, although hydroxide transport in the electrolyte-filled porous
separator follows different laws than in the AEMs; (d) the layers have equal
thickness; and (e) ion migration in the electric field is not resolved
explicitly. Instead, hydroxide transport is described by an effective
diffusion process driven by the prescribed boundary fluxes. Removing these
simplifications, in particular coupling the hydroxide and water transport
equations, leads to a system of coupled nonlinear PDEs, which we leave for
future work (cf. Sec.~\ref{sec:conclusions}).

\subsection{Steady state analytical solution}

We seek a steady state solution to the diffusion problem first, such that the time evolution becomes a relaxation to the final steady state. Since the Neumann boundary conditions \eqref{eq:pde_bc} prescribe the same flux at both ends of the domain, the total mass is conserved thus allowing the existence of the steady state solution. The steady state solution $c_s(x)$ is defined as a piecewise function
\begin{equation*}
    %\label{eq:c_s}
    c_s(x) = c_{s,j}(x)\,,\quad \tilde{x}_{j - 1} \leq x < \tilde{x}_j\,,\quad j = 1, \dots, m\,,
\end{equation*}
where $c_{s,j}(x)$ corresponds to the $j$-th layer. First, to determine the expression for $c_s(x)$, each piece $c_{s,j}(x)$ is subjected to the steady state condition
\begin{equation*}
    \frac{\partial c_{s,j}}{\partial t} = 0 \quad \Leftrightarrow \quad \frac{d}{dx}\left(D(c_{w,j}(x))\frac{dc_{s,j}}{dx}\right) = 0\,.
\end{equation*}
Integrating the equation above once results in a constant flux $J_{s,j}$:
\begin{equation*}
    %\label{eq:J_sj}
    D(c_{w,j}(x))\frac{dc_{s,j}}{dx} = J_{s,j}\,.
\end{equation*}
Integrating the equation a second time results in the formula for $c_{s,j}(x)$ when $a_{w,j} \neq 0$:
\begin{equation}
    \label{eq:c_sj_neq0}
    c_{s,j}(x) = \underbrace{\frac{J_{s,j}}{a_{w,j}\sqrt{\Delta}}\ln\left\lvert\frac{c_{w,j}(x) - r_1}{c_{w,j}(x) - r_2}\right\rvert}_{\tilde{c}_{s,j}(x)} + b_{s,j}\,,
\end{equation}
and for $a_{w,j} = 0$:
\begin{equation}
    \label{eq:c_sj_eq0}
    c_{s,j}(x) = \underbrace{\frac{J_{s,j}}{D(c_{w,j}(x))}x}_{\tilde{c}_{s,j}(x)} + b_{s,j}\,.
\end{equation}
Next, we impose continuity conditions at the interfaces to enforce correct physical behavior and determine the unknown coefficients $J_{s,j}$ and $b_{s,j}$. Imposing flux continuity
\begin{equation*}
    \lim_{x \rightarrow \tilde{x}_j^-} D(c_{w}(x)) \frac{dc_s}{dx} = \lim_{x \rightarrow \tilde{x}_j^+} D(c_w(x))\frac{dc_s}{dx}\,,
\end{equation*}
results immediately in all fluxes being equal to the global flux $J_s$:
\begin{equation*}
    J_{s,1} = J_{s,2} = \dots = J_{s,m} = J_s\,.
\end{equation*}
Using Eq.~\eqref{eq:pde_bc}, the global flux $J_s$ is,
\begin{equation*}
    %\label{eq:J_s}
    J_s = -\beta.
\end{equation*}
Imposing field continuity at the interfaces
\begin{equation*}
    \lim_{x \rightarrow \tilde{x}_j^-} c_s(x) = \lim_{x \rightarrow \tilde{x}_j^+} c_s(x)\,,
\end{equation*}
results in the following recurrence relation:
\begin{equation*}
    \tilde{c}_{s,j}(\tilde{x}_j) + b_{s,j} = \tilde{c}_{s,j + 1}(\tilde{x}_j) + b_{s,j + 1}\,,
\end{equation*}
giving rise to the formula for $b_{s,j}$ in terms of the unknown $b_{s,1}$:
\begin{equation}
    \label{eq:b_sj}
    b_{s,j} = b_{s,1} + \sum_{k = 1}^{j - 1}(\tilde{c}_{s,k}(\tilde{x}_k) - \tilde{c}_{s,k + 1}(\tilde{x}_k))\,.
\end{equation}
To determine $b_{s,1}$, we combine Eq.~\eqref{eq:b_sj} with the mass conservation equation
\begin{equation}
    \label{eq:mass_conservation}
    \int_{\tilde{x}_0}^{\tilde{x}_m}c_0(x)dx = \int_{\tilde{x}_0}^{\tilde{x}_m}c_s(x)dx\,,
\end{equation}
resulting in the expression for $b_{s,1}$:
\begin{equation}
    \label{eq:b_s1}
    \begin{split}
        b_{s,1} = \frac{1}{\tilde{x}_m - \tilde{x}_0}\Bigg(I_0\vert_{\tilde{x}_0}^{\tilde{x}_m} - \sum_{j = 1}^m \tilde{I}_j\vert_{\tilde{x}_{j - 1}}^{\tilde{x}_j} - \sum_{j = 1}^{m - 1}(\tilde{x}_m - \tilde{x}_j)(\tilde{c}_{s,j}(\tilde{x}_j) - \tilde{c}_{s,j + 1}(\tilde{x}_j))\Bigg)\,.
    \end{split}
\end{equation}
Detailed derivations of Eqs.~\eqref{eq:c_sj_neq0}, \eqref{eq:c_sj_eq0} and \eqref{eq:b_s1} are presented in Appendix \ref{app:steady_state}. The steady-state solution for $\beta = -0.5$ is presented in Fig.~\ref{fig:steady_state_solution}(c).

\subsection{Time-dependent analytical solution}

\begin{figure}[h]
    \centering
    \includegraphics[width=0.8\textwidth]{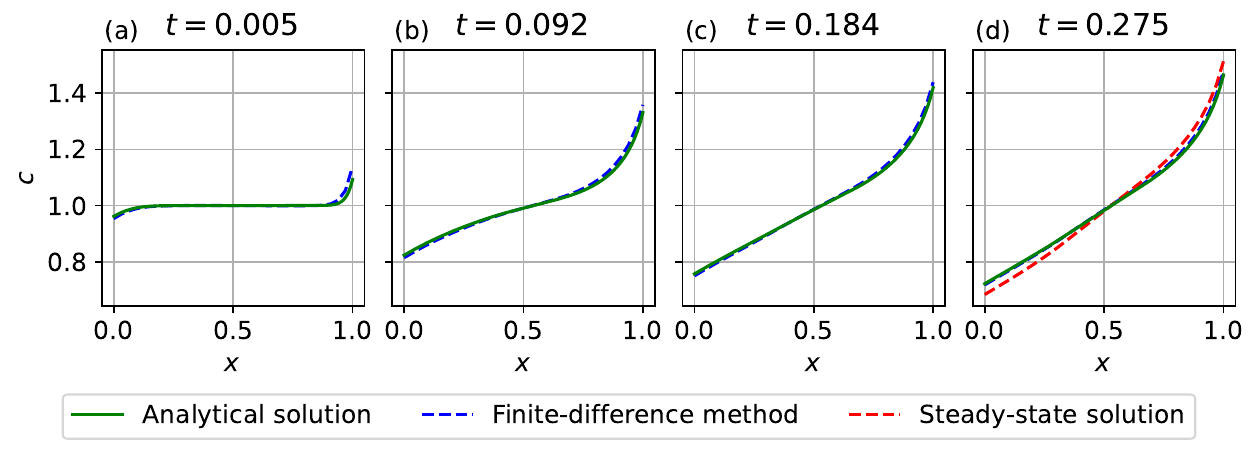}
    \caption{Analytical solution compared at different time instants together with the finite-difference solution for $\beta = -0.5$. Panel (a) shows the solution near the initial conditions, panels (b) and (c) depict time evolution at different time instants, and panel (d) demonstrates how the analytical and numerical finite-difference solutions tend to the steady state solution.}
    \label{fig:analytical_solution}
\end{figure}

We continue now by decomposing the solution in terms of the steady-state solution $c_s(x)$ and the transient solution $\tilde c(x, t)$:
\begin{equation}
    \label{eq:c_s_tilde_c_decomposition}
    c(x, t) = c_s(x) + \tilde c(x, t) \,.
\end{equation}
Then, Eq.~\eqref{eq:pde} reduces to the equation in terms of $\tilde c(x, t)$ with initial conditions
\begin{equation*}
    \tilde c_0(x) = c_0(x) - c_s(x) \,,
\end{equation*}
and the homogeneous Neumann boundary conditions
\begin{equation*}
    \frac{\partial \tilde c}{\partial x}\bigg\vert_{x = \tilde{x}_0} = 0 \quad \text{and} \quad \frac{\partial \tilde c}{\partial x}\bigg\vert_{x = \tilde{x}_m} = 0\,.
\end{equation*}
In each interval $(\tilde x_{j - 1}, \tilde x_j)$, the solution $\tilde c(x, t)$ is separated into spatial and temporal modes $K_j(x)$ and $T(t)$, respectively:
\begin{equation*}
    \tilde c(x, t) = K_j(x)T(t) \,.
\end{equation*}
The spatial mode $K(x)$ is then governed by
\begin{equation}
    \label{eq:pde_K}
    \frac{d}{dx}\left(D(c_w(x))\frac{dK}{dx}\right) = -\sigma K(x) \,,
\end{equation}
where $\sigma$ is the eigenvalue of the diffusion operator. The temporal mode $T(t)$ admits the following solution:
\begin{equation*}
    T(t) = \exp(-\sigma t) \,.
\end{equation*}
When piece $j = 2$ is considered, since $c_{w,2} = b_{w,2}$, the solution reads
\begin{equation*}
    K_2(x) = A_2 \cos\left(\sqrt\frac{\sigma}{\gamma}(x - \tilde x_1)\right) + B_2 \sin\left(\sqrt\frac{\sigma}{\gamma}(x - \tilde x_1)\right) \,,
\end{equation*}
with $\gamma = D(b_{w,2})$. When $j = 1, 3$, Eq.~\eqref{eq:pde_K} can be related to the Legendre's differential equation
\begin{equation*}
    %\label{eq:pde_K_z_2}
    \frac{d}{dz_j}\left((1 - z_j^2)\frac{d\tilde K_j}{dz_j}\right) = -\nu_j(\nu_j + 1) \tilde K_j(z_j) \,,
\end{equation*}
with
\begin{equation*}
    %\label{eq:pde_z}
    K_j(x) = \tilde K_j(z_j(x)) \,, \quad  z_j(x) = \frac{2x - \rho_{1,j} - \rho_{2,j}}{\rho_{2,j} - \rho_{1,j}} \,, \quad \nu_j = -\frac{1}{2} + \frac{1}{2}\sqrt{1 - \frac{4\sigma}{a_{D,2}a_{w,j}^2}} \,,
\end{equation*}
where $\rho_{1,j} < \rho_{2,j}$ are the roots of $D(c_{w,j}(x))$. The solution is then
\begin{equation*}
    K_j(x) = A_j P(z_j(x); \nu_j) + B_j Q(z_j(x); \nu_j) \,,
\end{equation*}
where $P(z; \nu_j)$ and $Q(z; \nu_j)$ are Legendre functions of possibly non-integer degree $\nu_j$. Assuming continuity of $c_w(x)$, boundary conditions, solution- and flux-continuity are assembled to form a linear system
\begin{align*}
    K_1^\prime(\tilde x_0) &= 0 \,, \\
    K_j(\tilde x_j) - K_{j + 1}(\tilde x_j) &= 0 \,, \quad j = 1, 2 \,, \\
    K_j^\prime(\tilde x_j) - K_{j + 1}^\prime(\tilde x_j) &= 0 \,, \quad j = 1, 2 \,, \\
    K_3^\prime(\tilde x_3) &= 0 \,,
\end{align*}
which can be written as
\begin{equation}
    \label{eq:M}
    M(\sigma)v = 0\,, \quad \text{with} \quad v = [A_1, B_1, \dots, A_3, B_3]^T\,.
\end{equation}
Thus, the eigenvalues $\sigma_k$ are found by solving
\begin{equation*}
    \det M(\sigma_k) = 0 \,,
\end{equation*}
and the coefficients $A_{jk}$, $B_{jk}$ are then found by solving Eq.~\eqref{eq:M} for an eigenvalue of interest $\sigma_k$. The solution can then be written as
\begin{equation}
    \label{eq:pde_as}
    c(x, t) = c_s(x) + \sum_{k = 0}^\infty C_k K_{jk}(x)\exp(-\sigma_k t) \,, \quad \tilde{x}_{j - 1} \leq x < \tilde{x}_j\,,\quad j = 1, 2, 3 \,,
\end{equation}
where
\begin{equation*}
    C_k = \frac{\sum_{j = 1}^3 \int_{\tilde x_{j - 1}}^{\tilde x_j} \tilde c_0(x) K_{jk}(x)dx}{\sum_{j = 1}^3 \int_{\tilde x_{j - 1}}^{\tilde x_j} K_{jk}^2(x)dx} \,.
\end{equation*}
Comparison between the analytical solution and the finite-difference method, and their convergence to the steady-state solution for $\beta = -0.5$ are presented in Fig.~\ref{fig:analytical_solution}.

\subsection{Finite difference numerical method}

The numerical solution of the diffusion equation \eqref{eq:pde} can be obtained using the finite difference method (FDM). In the present case, we will compare our quantum algorithm with a conservative implicit FDM scheme, similar to \cite{Gubaev2026}. 

First, the problem is discretized uniformly in space and time, so that $x_j = x_0 + j\Delta x$ and $t_l = t_0 + l\Delta t$, with $x_0 = 0$ and $t_0 = 0$. The indices $j$ and $l$ satisfy $j = 0, \dots, N + 1$ and $l = 0, \dots, M - 1$. The spatial interval $x \in [\tilde x_0, \tilde x_m]$ is divided into $N$ internal and $2$ boundary nodes; therefore, $\Delta x = (\tilde x_m - \tilde x_0) \mathbin{/} (N + 1)$. To obtain a conservative scheme, the time derivative is discretized by a forward finite difference, while the outer and inner spatial derivatives are discretized by backward and forward finite differences, respectively:
\begin{equation*}
    \frac{c_j^{l + 1} - c_j^l}{\Delta t} = \frac{1}{\Delta x^2}\Big[D(c_w(x_j))\left(c_{j + 1}^{l + 1} - c_j^{l + 1}\right) - D(c_w(x_{j - 1}))\left(c_j^{l + 1} - c_{j - 1}^{l + 1}\right)\Big]\,.
\end{equation*}
Defining
\begin{equation*}
    r_j = -\frac{\Delta t}{\Delta x^2}D(c_w(x_j)) \quad \text{and} \quad s_j = 1 + \frac{\Delta t}{\Delta x^2}\left(D(c_w(x_{j - 1})) + D(c_w(x_j))\right)\,,
\end{equation*}
allows for a more explicit expression:
\begin{equation}
    \label{eq:fdm_discretization}
    \begin{split}
        r_{j - 1} c_{j - 1}^{l + 1} + s_j c_j^{l + 1} + r_j c_{j + 1}^{l + 1} = c_j^l\,.
    \end{split}
\end{equation}
Equation \eqref{eq:fdm_discretization} involves the boundary concentration $c_0^{l + 1}$ for $j = 1$ and $c_{N + 1}^{l + 1}$ for $j = N$. Discretizing the Neumann boundary conditions using a forward and a backward finite differences allows to express $c_0^{l + 1}$ and $c_{N + 1}^{l + 1}$ in terms of $c_1^{l + 1}$ and $c_N^{l + 1}$, respectively:
\begin{align}
    \label{eq:fdm_c_0_neumann}
    c_0^{l + 1} &= c_1^{l + 1} - \frac{\beta_0\Delta x}{D(c_w(x_0))}\,,\\
    \label{eq:fdm_c_Np1_neumann}
    c_{N + 1}^{l + 1} &= c_N^{l + 1} + \frac{\beta_L\Delta x}{D(c_w(x_{N + 1}))}\,.
\end{align}
Substituting the resulting expressions into Eq.~\eqref{eq:fdm_discretization} for $j\in\{1, N\}$ yields
\begin{align*}
    %\label{eq:fdm_c_1}
    (1 - r_1)c_1^{l + 1} + r_1 c_2^{l + 1} &= c_1^l - \frac{\Delta t}{\Delta x} \beta_0\,,\\
    %\label{eq:fdm_c_N}
    r_{N - 1} c_{N - 1}^{l + 1} + (1 - r_{N - 1}) c_N^{l + 1} &= c_N^l + \frac{D(c_w(x_N))\Delta t}{D(c_w(x_{N + 1}))\Delta x} \beta_L\,.
\end{align*}
The scheme can be expressed as a system of linear equations in terms of interior points only:
\begin{equation}
    \label{eq:fdm_lin_sys}
    Ac^{l + 1} = c^l + b\,,
\end{equation}
where matrix $A \in \mathbb{R}^{N \times N}$ and vector $b \in \mathbb{R}^N$ have the following structure:
\begin{equation}
    \label{eq:fdm_lin_sys_matrix}
    A = \begin{bmatrix}
        (1 - r_1) & r_1 &  &  & 0 \\
        r_1 & s_2 & r_2 & & \\
        & r_2 & s_3 & \ddots & \\
        & & \ddots & \ddots & r_{N - 1} \\
        0 & & & r_{N - 1} & (1 - r_{N - 1}) \\
    \end{bmatrix}\,, \quad
    b = \begin{bmatrix}
        -\frac{\Delta t}{\Delta x} \beta_0 \\
        0 \\
        \vdots \\
        0 \\
        \frac{D(c_w(x_N))\Delta t}{D(c_w(x_{N + 1}))\Delta x} \beta_L
    \end{bmatrix}\,.
\end{equation}
Thus, to obtain $c^{l + 1}$ given $c^l$, one has to solve Eq.~\eqref{eq:fdm_lin_sys} for interior points and then update the values of the boundary points using Eqs.~\eqref{eq:fdm_c_0_neumann} and \eqref{eq:fdm_c_Np1_neumann}.

Since $\beta_0 = \beta_L = -\beta$, the original PDE conserves mass, and therefore the discrete scheme above must ensure flux conservation. This means that it must satisfy $b_N = -b_1$ in Eqs.~\eqref{eq:fdm_lin_sys} and \eqref{eq:fdm_lin_sys_matrix}. To achieve this, the flux at the right boundary has to be corrected as follows:
\begin{equation*}
    \beta_L \rightarrow \beta_L^\prime = \frac{D(c_w(x_{N + 1}))}{D(c_w(x_N))}\beta_L\,,
\end{equation*}
and the FDM must solve a modified problem with $\beta_L^\prime$ instead of $\beta_L$. Based on the assumptions on $D(c)$ and $c_w(x)$, the modified $\beta_L^\prime$ approaches $\beta_L$ as $\Delta x \rightarrow 0$:
\begin{equation*}
    \beta_L^\prime = \beta_L + O(\Delta x)\,.
\end{equation*}
However, in the subsequent experiments, we solve for the transient solution $\tilde c(x, t)$, meaning that the Neumann boundary conditions become homogeneous and the correction above can be avoided.

\section{Variational quantum algorithm}

\begin{figure}[h]
    \centering
    \includegraphics[width=0.95\textwidth]{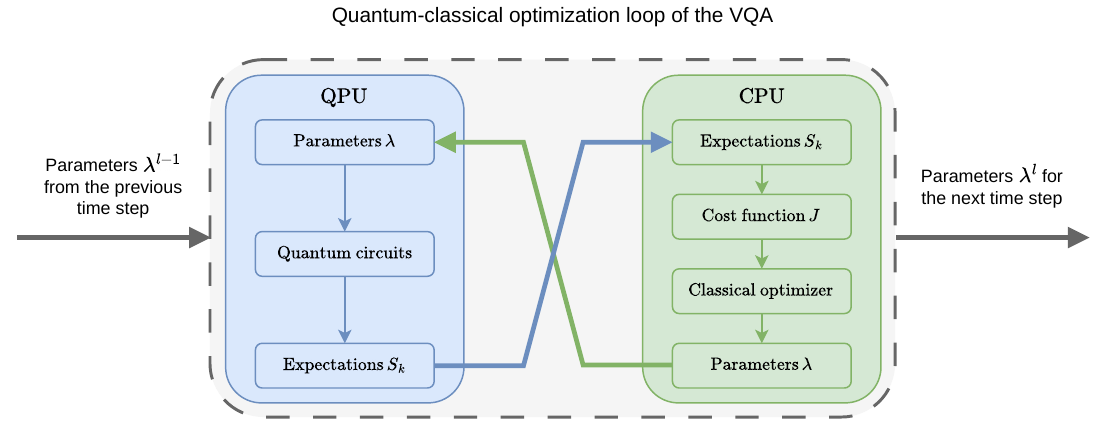}
    \caption{Illustration of a generic VQA applied to a PDE. QPU stands for quantum processing unit (quantum computer), and CPU stands for classical processing unit (classical computer). At each time step, an optimization problem is solved by a quantum-classical optimization loop. Once a classical optimizer reaches the termination criterion, the solution $\mathbf\lambda^l$ is obtained and passed to the next time step.}
    \label{fig:vqa}
\end{figure}

The fundamental idea of VQAs, a hybrid quantum-classical method, is to discretize a PDE in time into a sequence of ODEs and reformulate each ODE as an optimization problem, such that its cost function $J$ is expressed in terms of state overlaps and/or state expectations $S_k$. Moreover, the concentration profile at the $l$-th time step $c^l$ is encoded in a quantum state using a parameterized quantum circuit (PQC) characterized by a vector of variational parameters $\mathbf\lambda^l$. At each time step $l$, the optimization problem is solved by a quantum-classical optimization loop, in which the quantum computer evaluates the terms $S_k$ and the classical computer constructs the cost function $J$ and updates the variational parameters $\mathbf\lambda^l$ using a classical optimizer. Figure \ref{fig:vqa} illustrates this idea. When the optimization loop terminates (depending on the termination threshold of the optimizer), one obtains the solution $\mathbf\lambda^l$, which corresponds to the resolved concentration profile $c^l$. The solution $\mathbf\lambda^l$ is then passed to the next, $(l + 1)$-th time step, where it is used to describe the concentration profile at the previous time step and to serve as an initial guess for $\mathbf\lambda^{l + 1}$.

To implement a VQA, we apply the weak formulation framework proposed by Bengoechea et al. \cite{bengoechea2025towards}. In a weak formulation, instead of requiring the differential equation to hold pointwise, it is tested against functions $v \in V$, where $V$ is, in the present case, a Sobolev space. This results in linear operator equations in integral form, the weak formulation of the original equation. For the diffusion problem considered here, the linear operator equations are equivalent to the optimality condition of a minimization of a quadratic functional over the function space $V$. Replacing the originally infinite-dimensional $V$ with a finite-dimensional subspace then yields a spatial discretization of the problem and produces a finite-dimensional quadratic minimization problem amenable to the VQA paradigm. First, the time derivative is approximated using the backward finite difference formula
\begin{equation*}
    \frac{\partial c}{\partial t} = \frac{c^l - c^{l - 1}}{\Delta t} + \mathcal{O}(\Delta t)\,,
\end{equation*}
where $c^l = c(x, l\Delta t)$ is the spatial charge profile at $l$-th time instant, and $\Delta t$ is the integration time step. Therefore, the PDE is approximated by a second-order linear system of ODEs:
\begin{equation}
    \label{eq:semi_discrete_diffusion_equation}
    \frac{1}{\Delta t}c^l - \frac{d}{dx}\left(D(c_w(x))\frac{dc^l}{dx}\right) = \frac{1}{\Delta t}c^{l - 1}\,.
\end{equation}
The weak formulation of the obtained system of ODEs is given by (see Appendix \ref{app:vqa_weak_formulation})
\begin{equation*}
    %\label{eq:weak_formulation}
    \underbrace{\frac{1}{\Delta t}\int_\Omega v^lc^ldx - \int_\Omega v^l\frac{d}{dx}\left(D(c_w(x))\frac{dc^l}{dx}\right)dx - \beta_0v^l(0) + \beta_Lv^l(L)}_{a(v^l, c^l)} = \underbrace{\frac{1}{\Delta t}\int_\Omega v^lc^{l - 1}dx - \beta_0v^l(0) + \beta_Lv^l(L)}_{f(v^l)}\,,
\end{equation*}
for all test functions $v^l\in V$. Since $a(v^l, c^l)$ is a positive-definite symmetric bilinear form and $f(v^l)$ is a linear form, the weak formulation is equivalent to the following infinite-dimensional optimization problem:
\begin{equation}
    \label{eq:weak_formulation_optimization}
    \min_{c^l \in V} J(c^l) \quad \text{with} \quad J(c^l) = \frac{1}{2}a(c^l, c^l) - f(c^l)\,.
\end{equation}
According to the Ritz-Galerkin method, the space $V$ is replaced with a finite-dimensional space $\mathbb{R}^N$, leading to a finite-dimensional optimization problem. Approximating integrals in $a(c^l, c^l)$ and $f(c^l)$ using the midpoint rule and introducing quadratic forms compatible with the Hadamard test circuits (see Appendix \ref{app:vqa_cost_function} for details) results in
\begin{equation}
    \label{eq:discrete_cfw_optimization}
    \begin{split}
        \min_{c^l \in \mathbb{R}^N} J(c^l) \quad \text{with} \quad J(c^l) = \frac{\Delta x}{2 \Delta t}\sum_{j = 1}^N[c_j^l]^2 - \sum_{k = 0}^2 \frac{a_{D,k}}{\Delta x}S_{1k} + \sum_{k = 0}^2 \frac{a_{D,k}}{2\Delta x}S_{2k} + \sum_{k = 0}^2\frac{a_{D,k}}{2\Delta x}S_{3k} - \frac{\Delta x}{\Delta t}S_0 + S_\beta \,,
    \end{split}
\end{equation}
with sums $S_{1k}$, $S_{2k}$, $S_{3k}$, $S_0$ and $S_\beta$ given by
\begin{align*}
    S_{1k} &= c^l_N\tilde e_N c_w^k(x_N) c^l_1 + \sum_{j = 1}^{N - 1} c^l_j\tilde e_j c_w^k(x_j) c^l_{j + 1} \,, \\
    S_{2k} &= \sum_{j = 1}^N c^l_j\tilde e_j c_w^k(x_j) c^l_j \,, \\
    S_{3k} &= c^l_1\tilde e_N c_w^k(x_N) c^l_1 + \sum_{j = 1}^{N - 1} c^l_{j + 1} \tilde e_j c_w^k(x_j) c^l_{j + 1} \,, \\
    S_0 &= \sum_{j = 1}^N c_j^{l - 1} c_j^l \,, \\
    S_\beta &= \sum_{j = 1}^N \alpha_j c_j^l \,,
\end{align*}
where $\tilde e = [1, 1, \dots, 1, 0]^T \in \mathbb R^N$ and $\alpha = [\beta_0, 0, \dots, 0, -\beta_L]^T \in\mathbb R^N$. Equation~\eqref{eq:discrete_cfw_optimization} represents a finite-dimensional, quadratic, unconstrained optimization problem over $c^l$. Since the problem is to be solved using a VQA, the classical vectors $c^l$, $c_w$, $\tilde e$, and $\alpha$ must first be encoded in the amplitudes of a quantum state. A quantum state consisting of $n$ qubits is represented by a unit-norm complex-valued vector of dimension $N = 2^n$ and can encode data at $N$ grid points. Therefore, we introduce the corresponding quantum states and relate them to the aforementioned vectors as follows:
\begin{align}
    \label{eq:classical_quantum_vectors}
    c^l &= \lambda_0 \hat c^l\,, & c_w &= \lambda_w \hat c_w\,, & \tilde e &= \lambda_{\tilde e} \hat e\,, & \alpha &= \lambda_\alpha \hat \alpha\,, \\
    \hat c^l &= U(\mathbf\lambda^l)|0\rangle^{\otimes n}\,, & \hat c_w &= U_w |0\rangle^{\otimes n}\,, & \hat e &= U_{\tilde e}|0\rangle^{\otimes n}\,, & \hat\alpha &= U_\alpha |0\rangle^{\otimes n}\,, \notag
\end{align}
where $\hat c^l$, $\hat c_w$, $\hat e$, and $\hat\alpha$ are quantum states that encode the respective classical vectors, and $\lambda_0$, $\lambda_w$, $\lambda_{\tilde e}$, and $\lambda_\alpha$ are the corresponding normalization constants such that
\begin{align}
    \label{eq:norm_const}
    \lvert \lambda_0^l \rvert &= \lVert c^l \rVert\,, & \lambda_w &= \lVert c_w \rVert\,, & \lambda_{\tilde e} &= \lVert \tilde e \rVert\,, & \lambda_\alpha &= \lVert \alpha \rVert\,.
\end{align}
As can be seen, the classical vectors are proportional to the quantum states, which are generated by the unitary operators $U(\mathbf\lambda^l)$, $U_w$, $U_{\tilde e}$, and $U_\alpha$ acting on the initial quantum state $|0\rangle^{\otimes n}$. The unitary operators are implemented as $n$-qubit quantum circuits. Specifically, $U(\mathbf\lambda^l)$ is implemented as a PQC with $N_\lambda$ variational parameters, denoted by $\mathbf\lambda^l\in\mathbb R^{N_\lambda}$. The normalization constants are required because the quantum states are normalized, whereas the corresponding classical vectors can have arbitrary norm. The optimization problem \eqref{eq:discrete_cfw_optimization} for the VQA can now be reformulated in terms of the introduced quantum states, normalization constants, and the variational-parameter vector $\mathbf\lambda^l$:
\begin{equation}
    \label{eq:discrete_weak_formulation_optimization}
    \begin{split}
        \min_{\lambda_0^l \in \mathbb R, \mathbf\lambda^l \in \mathbb R^{N_\lambda}} J(\lambda_0^l, \mathbf\lambda^l) \quad \text{with} \quad J(\lambda_0^l, \mathbf\lambda^l) &= \frac{\Delta x}{2 \Delta t}[\lambda_0^l]^2 - \sum_{k = 0}^2 \frac{a_{D,k}}{\Delta x}\lambda_{\tilde e}\lambda_w^k[\lambda_0^l]^2\hat S_{1k} + \sum_{k = 0}^2 \frac{a_{D,k}}{2\Delta x}\lambda_{\tilde e}\lambda_w^k[\lambda_0^l]^2\hat S_{2k} \\
        &+ \sum_{k = 0}^2\frac{a_{D,k}}{2\Delta x}\lambda_{\tilde e}\lambda_w^k[\lambda_0^l]^2\hat S_{3k} - \frac{\Delta x}{\Delta t}\lambda_0^{l - 1}\lambda_0^l \hat S_0 + \lambda_\alpha\lambda_0^l\hat S_\beta \,,
    \end{split}
\end{equation}
where hats over $S_{1k}$, $S_{2k}$, $S_{3k}$, $S_0$, $S_\beta$ indicate that the quantum states $\hat c^l$, $\hat c_w$, and $\hat\alpha$ instead of the classical vectors $c^l$, $c_w$, and $\alpha$ are used. Note that the cost function is minimized over $\lambda_0^l$ and $\mathbf\lambda^l$, which together determine the charge profile $c^l$. The normalization constant $\lambda_0^l$ in Eq.~\eqref{eq:norm_const} is deliberately defined up to a sign to avoid imposing a non-negativity constraint on it. This is consistent with the relation between $c^l$ and $\hat c^l$ in Eq.~\eqref{eq:classical_quantum_vectors}.

\begin{figure}[h]
    \centering
    \includegraphics[width=0.7\textwidth]{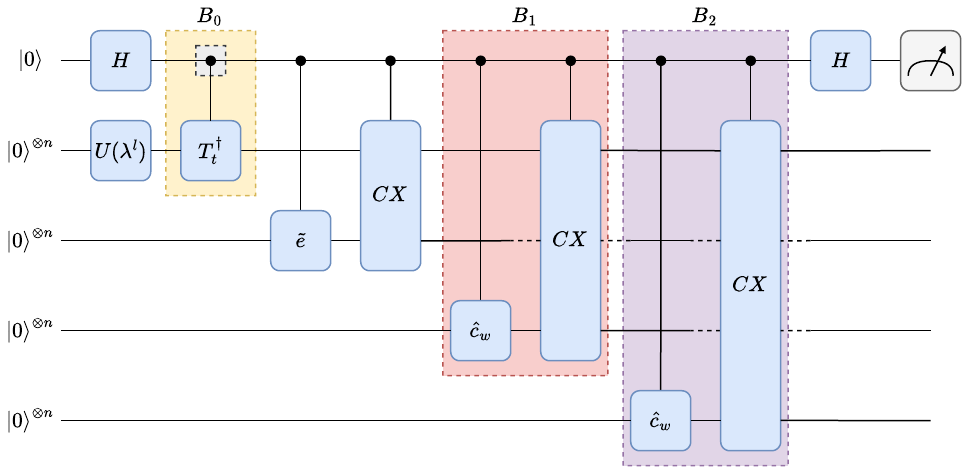}
    \caption{Quantum circuit for computing terms $\hat S_{1k}$, $\hat S_{2k}$ and $\hat S_{3k}$ of the cost function. Dashed wires indicate that the corresponding gate does not act on the respective qubits.}
    \label{fig:quantum_circuits_1}
\end{figure}

The cost function in Eq.~\eqref{eq:discrete_weak_formulation_optimization} contains the sums $S_{1k}$, $S_{2k}$, $S_{3k}$, $S_0$, and $S_\beta$, which, in the present case, can be evaluated using the Hadamard-test circuits similar to those in \cite{bengoechea2025towards}. The quantum circuits for computing $\hat S_{1k}$, $\hat S_{2k}$ and $\hat S_{3k}$ are displayed in Fig.~\ref{fig:quantum_circuits_1}. To evaluate the sums $\hat S_{1k}$, the circuit is executed with the controlled block $B_0$ present. For the evaluation of the sums $\hat S_{2k}$, block $B_0$ is omitted entirely. To compute the sums $\hat S_{3k}$, block $B_0$ is included but is not controlled by the ancilla qubit. Depending on the value of $k$, blocks $B_1$ and $B_2$ are included as follows: for $k = 0$, both blocks are omitted; for $k = 1$, only block $B_1$ is included; for $k = 2$, both blocks $B_1$ and $B_2$ are included. The number $k$, the degree of nonlinearity of a sum, and the number of quantum registers are interrelated. Namely, if a sum contains $c_w^k(x_j)$ raised to the power of $k\in\{1,2\}$, then %$k = 1, 2$, 
$k$  additional registers are introduced to store the values $c_w(x_j)$ that will be subsequently multiplied by the Hadamard test. The gates $T_t\dagger$ and CX are the shift-circuit and the cascaded CNOT circuit, respectively, see, e.g., \cite{bengoechea2025towards}. The $\tilde e$ gate is a circuit that prepares the state $\hat e = \lambda_{\tilde e}^{-1}[1, 1, \dots, 1, 0]$ using the state preparation algorithm in \cite{Gubaev2026}. It can also be prepared using the Grover-Rudolph algorithm \cite{Falco2026}. The $\hat c_w$ gate is a state preparation circuit for $\hat c_w(x_j)$.

\begin{figure}[h]
    \centering
    \includegraphics[width=0.95\textwidth]{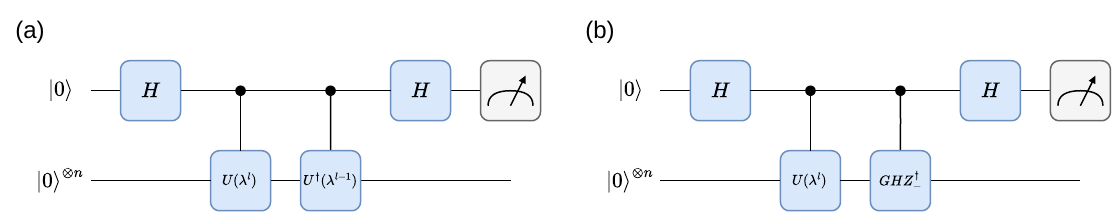}
    \caption{Quantum circuits for computing (a) $\hat S_0$ and (b) $\hat S_\beta$.}
    \label{fig:quantum_circuits_34}
\end{figure}

\begin{figure}[h]
    \centering
    \includegraphics[width=0.7\textwidth]{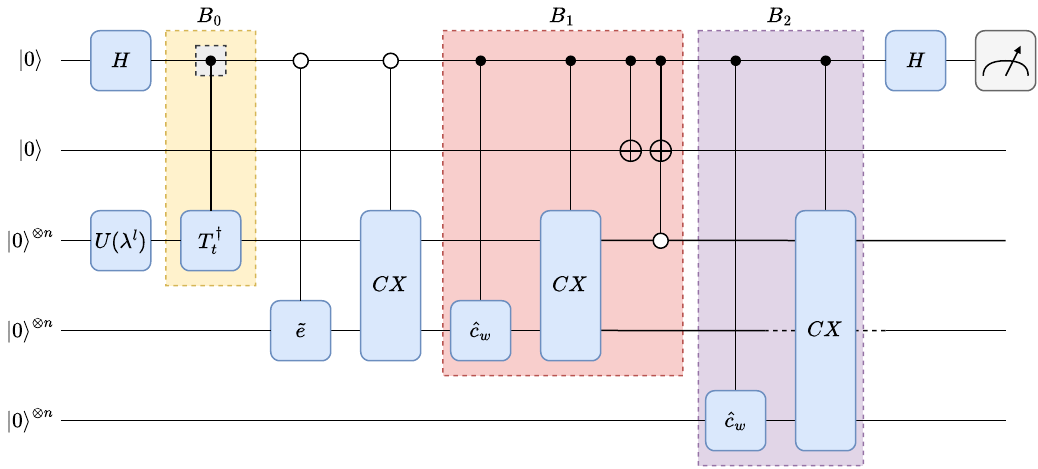}
    \caption{Alternative quantum circuit for computing terms $\hat S_{1k}$, $\hat S_{2k}$ and $\hat S_{3k}$ for $k \geq 1$ of the cost function. Dashed wires indicate that the corresponding gate does not act on the respective qubits.}
    \label{fig:quantum_circuits_2}
\end{figure}

To evaluate the sums $\hat S_0$ and $\hat S_\beta$, we use circuits depicted in Fig.~\ref{fig:quantum_circuits_34}(a) and (b), respectively. When $\beta_0 = \beta_L$ as is in the present case, the sum $\hat S_\beta$ is essentially an overlap between the quantum state encoding the solution $\hat c^l = U(\mathbf\lambda^l)\vert0\rangle^{\otimes n}$ and a Greenberger–Horne–Zeilinger (GHZ) state \cite{Greenberger1989}, specifically the GHZ-minus state $\vert\text{GHZ}_-\rangle$:
\begin{align*}
    \hat S_\beta = \langle\text{GHZ}_-^\dagger\vert U(\mathbf\lambda^l)\vert0\rangle^{\otimes n} \quad\text{with}\quad \vert\text{GHZ}_-\rangle = \frac{1}{\sqrt 2}\vert0\rangle^{\otimes n} - \frac{1}{\sqrt 2}\vert1\rangle^{\otimes n} \,.
\end{align*}
Note that if $\beta_0 = \beta_L = 0$, the term $\hat S_\beta$ in Eq.~\eqref{eq:discrete_weak_formulation_optimization} vanishes, and the circuit depicted in Fig.~\ref{fig:quantum_circuits_34}(b) is not used.
The number of registers in the circuits $\hat S_{1k}$, $\hat S_{2k}$ and $\hat S_{3k}$ can be reduced for $k \geq 1$ at the expense of introducing an additional ancilla qubit and a multi-controlled NOT (MCX) gate, as shown in Fig.~\ref{fig:quantum_circuits_2}. However, this is merely a trade-off, as the additional MCX gate considerably increases the circuit depth. Hence, this circuit can be used, for example, for simulations when the number of qubits is constrained by the quantum simulator. To summarize, the different problem-specific terms that contribute to the cost function $J$ require specific PQCs which are combined in a Hadamard test that obtains $J$ from repeated processing and measurement. This principle is the same for models 1 and 2.

\section{Results}

In the following, we present the results of the VQA
simulations for Model 2. They are performed using Python with the quantum simulation software Qiskit version 2 \cite{qiskit} in ideal state-vector and shot-based simulations applying 3- to 5-qubit ansatz circuits. First, ideal state-vector simulations of the VQA are performed. Their results are subsequently compared with the analytical and FDM solutions to validate the proposed methodology for modeling hydroxide-ion transport in a membrane under the influence of water concentration. Because the VQA is based on the Hadamard test, under realistic assumptions, the cost function is estimated by averaging measurements from repeated quantum-circuit executions, known as shots. It is therefore necessary to assess the VQA in the presence of shot noise. Thus, we additionally simulate hydroxide-ion transport using 3 and 4 qubits with shot noise and compare the VQA results with those obtained using the FDM to assess the applicability of the proposed methodology under realistic assumptions. Note that the quantum-circuit noise model is not included in the shot-based experiments. Finally, we introduce a new approach to optimizing PQC structure based on cardinality-constrained optimization and demonstrate its potential using a simple heuristic algorithm.

\subsection{Quantum simulation parameters}
\begin{figure}[h]
    \centering
    \includegraphics[width=0.5\textwidth]{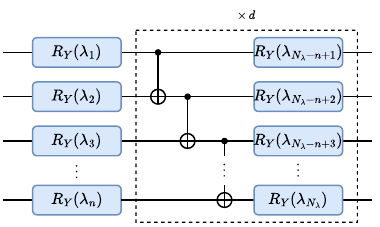}
    \caption{The real-valued parameterized quantum circuit (PQC) with $n$ qubits, $d$ layers and $N_\lambda$ parameters in total.}
    \label{fig:pqc}
\end{figure}

The Eq.~\eqref{eq:pde} was solved approximately for $M + 1 = 40$ time steps with an integration step width $\Delta t = \Delta x^2/2$ and a spatial step width $\Delta x = L/(2^5 + 1)$ using the FDM and VQA methods with $\tilde x_0 = 0$, $\tilde x_m = L = 1$, $\beta = -0.5$ and $N \in \{8,16,32\}$ with ideal state-vector and shot-based simulations. The water concentration profile and water concentration-dependent diffusivity coefficients are reported in Table \ref{tab:coefficients}. The parameterized quantum circuit (PQC) used in all experiments is depicted in Fig.~\ref{fig:pqc}. It generates real-valued quantum states, and its expressibility is analyzed in \cite{Gubaev2026}. The number of layer repetitions is $d = \lceil (2^n-n) / n\rceil$ for all 3-, 4-, and 5-qubit experiments, and the number of gates is $N_\lambda = (d + 1)n$, meaning that the number of variational parameters is at least the number of grid points $N$. In all experiments, Eq.~\eqref{eq:pde} is solved for the transient solution $\tilde c(x, t)$, which is then combined with the steady-state solution $c_s(x)$ to produce the full hydroxide-ion concentration $c(x, t)$ as prescribed by Eq.~\eqref{eq:c_s_tilde_c_decomposition}. This also means that $\alpha = [0, 0, \dots, 0]^T$ in the VQA algorithm, and consequently, the circuit depicted in Fig.~\ref{fig:quantum_circuits_34}(b) is not employed. Thus, a total of 10 circuits are employed. The solution is then compared with the FDM result and the analytical solution. The analytical solution is approximated by truncating the infinite series in Eq.~\eqref{eq:pde_as} to 200 terms.

\subsection{State-vector quantum simulations}

\begin{figure}[h]
    \centering
    \includegraphics[width=0.8\textwidth]{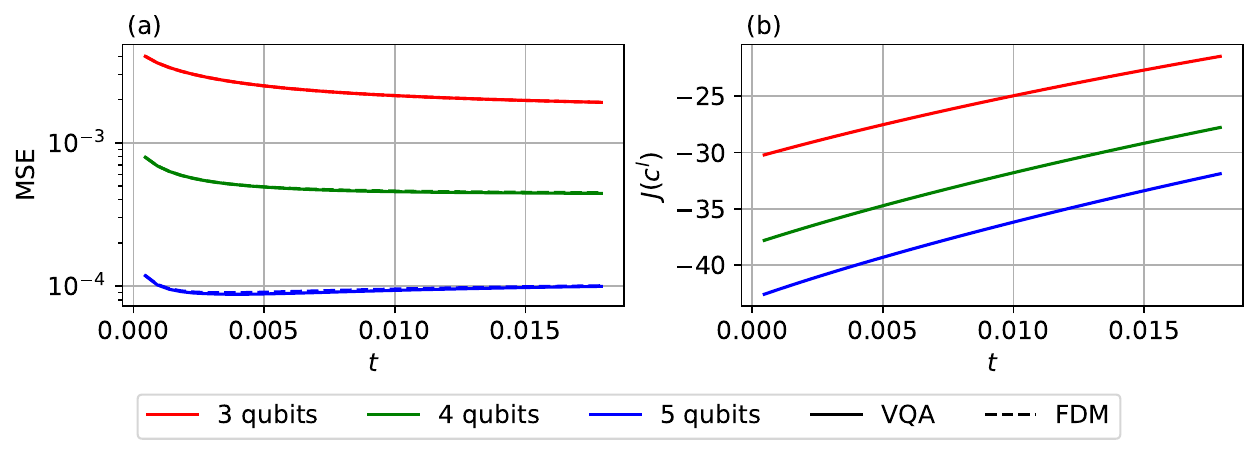}
    \caption{Mean squared error (MSE) versus time of the FDM and VQA solutions relative to the analytical solution obtained with 3-, 4-, and 5-qubit state-vector simulations. (a) MSE of the FDM and VQA. (b) VQA cost function versus time.}
    \label{fig:sv_mse}
\end{figure}

\begin{figure}[h]
    \centering
    \includegraphics[width=0.85\textwidth]{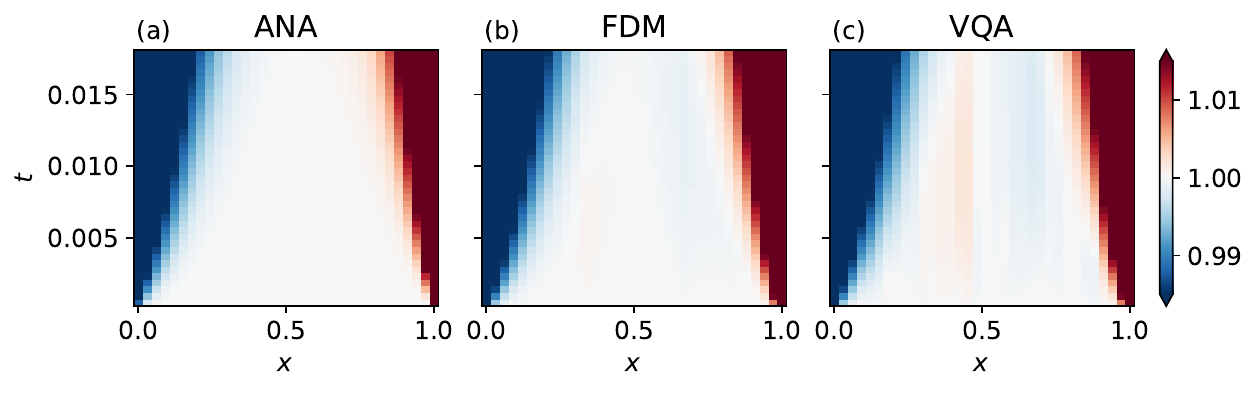}
    \caption{Comparison between the time evolutions using (a) the analytical solution, (b) the FDM, (c) the VQA for $n = 5$ qubits. Data are shown in a space-time plot. The concentration values are given by the legend to the right that holds for all three panels.}
    \label{fig:sv_imshow}
\end{figure}

\begin{figure}[h]
    \centering
    \includegraphics[width=0.85\textwidth]{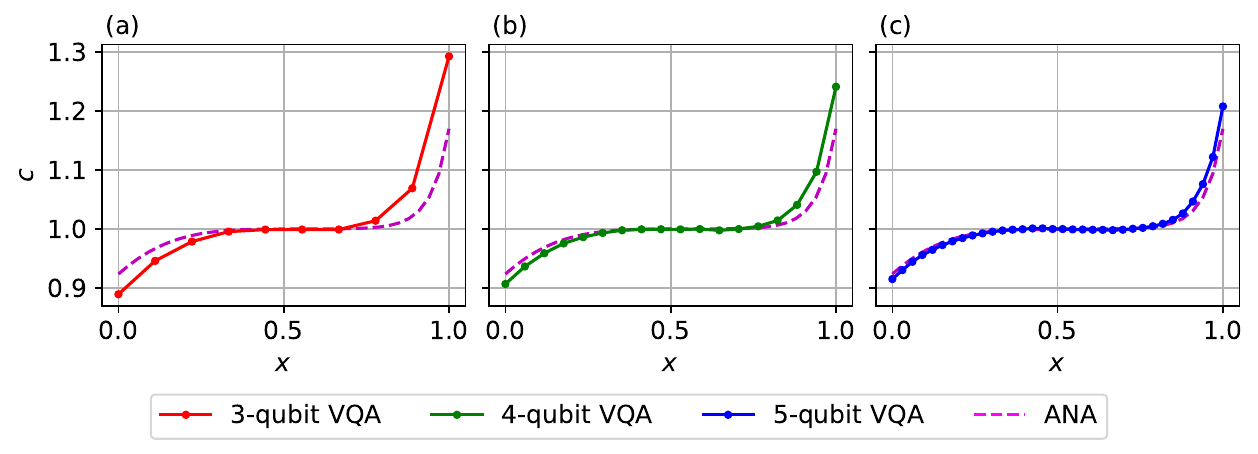}
    \caption{Concentration profiles of the VQA with respect to cross-membrane direction $x$ and the analytical solution at $t = 0.018$ for 3-, 4-, and 5-qubit state-vector experiments.}
    \label{fig:sv_profiles}
\end{figure}

For the state-vector simulations, we use the BFGS algorithm to minimize the unconstrained objective in Eq.~\eqref{eq:discrete_weak_formulation_optimization}. Since the objective is nonconvex, BFGS is used to obtain a stationary point. This does not guarantee a global minimum. The resulting solutions are used to assess the proposed methodology by comparison with the analytical and the FDM solutions. Although the BFGS algorithm performs poorly in the presence of hardware and shot noise, it demonstrates adequate performance in ideal state-vector simulations \cite{Wang2026}. In the following state-vector simulations, we used SciPy’s implementation of the BFGS algorithm (version 1.17.1) \cite{2020SciPy-NMeth}. The maximum number of iterations of 200 and the condition $\lVert\nabla J(\lambda_0, \lambda)\rVert_2 \leq 10^{-4}$ were imposed as the termination criteria. Figure~\ref{fig:sv_mse} shows the mean squared error (MSE) of the FDM and VQA solutions relative to the analytical solution for the 3-, 4-, and 5-qubit state-vector simulations.
%-------------------------
%-------------------------
As can be seen, the MSEs of the FDM and VQA solutions are in close agreement, showing convergent behavior. In addition, increasing the number of qubits reduces the overall MSE for both methods. Figure~\ref{fig:sv_imshow} shows time evolutions for $n = 5$ qubits obtained with the analytical solution, the FDM, and the VQA.
%-------------------------
%-------------------------
Figure~\ref{fig:sv_profiles} presents a comparison between the VQA concentration profiles and the analytical solution at $t = 0.018$ for $n = 3$, $4$, and $5$ qubits. As can be seen, the agreement between the VQA and the analytical solution near boundaries is poor when 3 qubits are employed, however, increasing the number of qubits improves the accuracy.
%-------------------------
%-------------------------
This behavior is not inherent to the VQA but rather to the chosen discretization scheme and the discretization of the boundary conditions. Thus, in state-vector simulations, the VQA exhibits behavior similar to that of the FDM.

\subsection{Shot-based quantum simulations}

Shot-based quantum simulations include the measurement process; initially identically prepared simulations are repeated $N_s$ times (termed shots), such that the distribution of the amplitudes of the quantum state is reproduced. The standard deviation of the shot noise decreases as $1/\sqrt{N_s}$. For the shot-based quantum simulations of the VQA, the following optimization methods were used: (1) Covariance Matrix Adaptation Evolution Strategy (CMA-ES) \cite{Hansen2023} is a Monte-Carlo algorithm for black-box optimization. (2) Bound Optimization by Quadratic Approximation (BOBYQA) \cite{Cartis2019} is an iterative trust-region-based derivative-free optimization algorithm without requiring gradients or Hessian evaluations. (3) NOMAD is a mesh-adaptive direct search (MADS) algorithm \cite{Audet2022algorithm}. Finally, (4) StoMADS is a stochastic MADS algorithm \cite{Audet2019stomads} for noisy cost functions. 

The optimization algorithms mentioned above were run using Python and the corresponding packages, except for StoMADS. The Python packages pycma (version 4.4.4), Py-BOBYQA (version 1.5.0), and SQNomad (version 0.2.2) were used for CMA-ES, BOBYQA, and NOMAD, respectively. SQNomad is a Python implementation of NOMAD version 4.0.0-beta-2. StoMADS is originally implemented in MATLAB. To run StoMADS from Python, we used MATLAB Engine for Python (version 24.1) to launch and interact with a MATLAB R2024a session, where the StoMADS implementation itself runs.

\begin{figure}[h]
    \centering
    \includegraphics[width=0.85\textwidth]{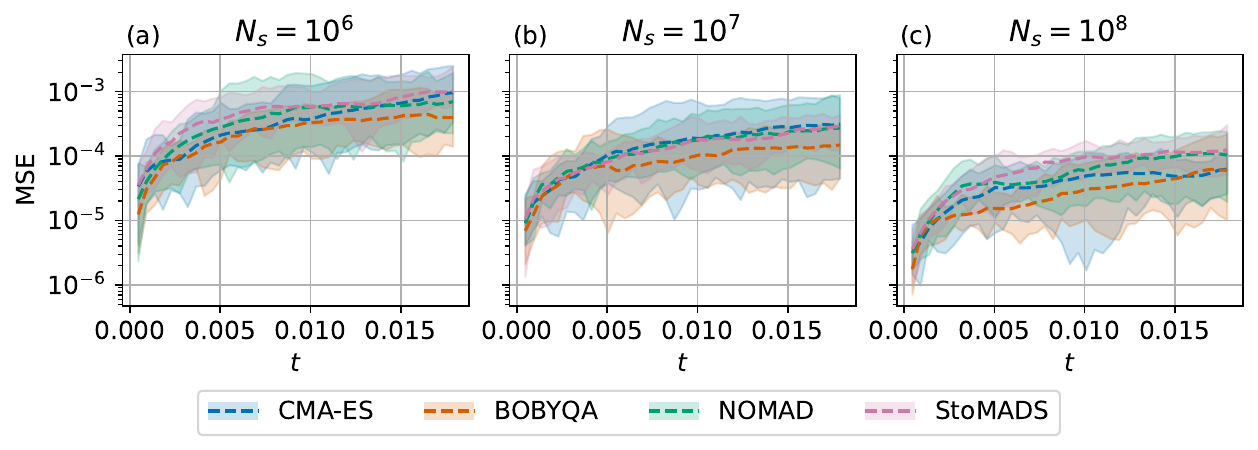}
    \caption{MSE versus time for different optimization schemes that are indicated in the legend. These are CMA-ES, BOBYQA, NOMAD, and StoMADS for (a) $10^6$, (b) $10^7$, and (c) $10^8$ shots. Dashed lines indicate the average MSE, while the error bands indicate the minimum and maximum MSE values.}
    \label{fig:sb_mse}
\end{figure}

\begin{figure}[h]
    \centering
    \includegraphics[width=0.85\textwidth]{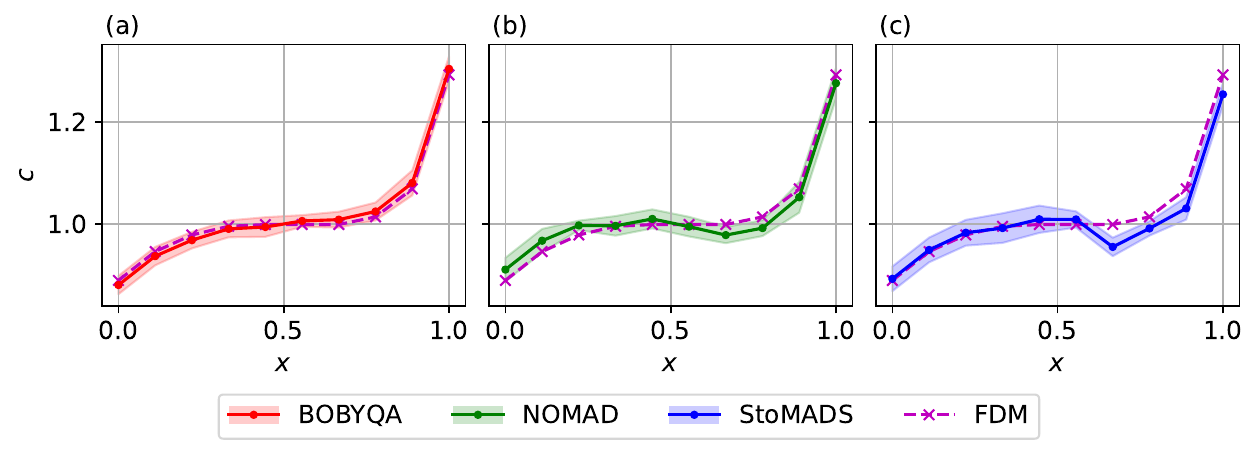}
    \caption{Concentration profiles obtained using the VQA and the FDM at $t = 0.018$ for 3-qubit shot-based experiments with $N_s = 10^6$, using the classical optimization schemes (a) BOBYQA, (b) NOMAD, and (c) StoMADS. Solid lines indicate the average concentration across 10 runs, while the error bands correspond to the standard deviation.}
    \label{fig:sb}
\end{figure}

We consider the $n=3$ qubit case, with each method allowed a maximum of $1000$ evaluations of the cost function in Eq.~\eqref{eq:discrete_weak_formulation_optimization}. The algorithms were run using the default settings of the corresponding Python packages and MATLAB implementation. The MSEs between the shot-based VQA and FDM solutions obtained using $N_s \in \{ 10^6 ,  10^7 ,10^8\}$ shots are shown in Fig.~\ref{fig:sb_mse}. Since each run produces different outcomes, each method was executed 10 times, allowing the average, minimum, and maximum MSE values to be computed. As can be seen, in contrast to the state-vector simulations, the MSE tends to increase over time in the presence of shot noise for all methods. Increasing the number of shots reduces the overall MSE.
BOBYQA has demonstrated the best performance in terms of the average MSE, while both BOBYQA and CMA-ES achieved favorable minimum MSE values. However, CMA-ES has also exhibited high MSE values, especially for $N_s = 10^7$. Figure~\ref{fig:sb} shows a comparison between concentration profiles at time $t = 0.018$ produced by BOBYQA, NOMAD, and StoMADS when $n = 3$ and $N_s = 10^6$ are used.
On average, BOBYQA yields the concentration profile closest to the FDM solution, with small variations around the mean, while NOMAD and StoMADS exhibit increased oscillations around the FDM solution and higher overall variation. However, it is worth mentioning that the obtained results do not indicate the superiority of BOBYQA but merely the fact that its default rules for choosing the tuning parameters were adequate for the present case study. Careful tuning of NOMAD and StoMADS, however, may improve the results, although this task is highly nontrivial and lies outside the scope of this study.

The obtained results demonstrate that the proposed VQA algorithm can solve the problem for moderate numbers of qubits in the presence of shot noise. Beyond tuning the optimization algorithms, further investigations should examine whether adaptive shot-allocation strategies can improve performance and how circuit noise may affect it. The large number of shots required remains a bottleneck for the VQA paradigm, limiting its applicability to large grid sizes.

\subsection{Cardinality-constrained optimization problem}

VQAs rely on a parametric quantum circuit (PQC), which represents a nonlinear mapping between continuous variables, such as gate parameters, and quantum amplitudes. One prominent example of a PQC is the hardware-efficient ansatz (HEA). These HEAs follow a simple architecture consisting of alternating layers of single-qubit rotations and short-range entangling gates, without requiring prior physical knowledge of the problem. This simplicity, however, comes at the cost of encountering barren plateaus in the high-dimensional parameter space \cite{He2026}, which hinder the trainability of a PQC and severely slow down the convergence of a classical optimizer. To mitigate the problem, various sparsity-inducing and evolutionary pruning strategies have been proposed \cite{Raymond2025, Kulshrestha2024, Chen2024, Sim2021, Bilkis2023} that start with a generic PQC and subsequently reduce its number of gates. Specifically, evolutionary pruning strategies stochastically grow the circuit and then simplify it to prevent its continuous growth \cite{Bilkis2023}.

In this work, we propose exploring a different approach that limits the number of used gates at each time step by introducing a cardinality constraint into the VQA optimization problem \eqref{eq:discrete_weak_formulation_optimization}. Therefore, we present a new {\it cardinality-constrained} optimization problem
\begin{equation}
    \label{eq:ccopt}
    \begin{split}
        \min_{\lambda_0^l \in\mathbb R,\,\mathbf\lambda^l \in\mathbb R^{N_\lambda}} \quad & J(\lambda_0^l, \mathbf\lambda^l) \\
        \text{s.t.} \quad & \lvert| \mathbf\lambda^l \rvert|_0 \leq \hat N_\lambda
    \end{split}
\end{equation}
where $\lambda_0^l\in\mathbb R$, $\mathbf\lambda^l \in \mathbb R^{N_\lambda}$, $\hat N_\lambda < N_\lambda$ and $\lvert| \mathbf\lambda^l \rvert|_0$ is the number of nonzero entries in $\mathbf\lambda^l$. Solving the optimization problem \eqref{eq:ccopt} minimizes the original cost function while reducing the number of gates used from $N_\lambda$ to $\hat N_\lambda$. The problem can be reformulated as a mixed-integer nonlinear programming (MINLP) problem or can be approximated 
by using techniques such as continuous reformulation. However, solving the problem directly using these approaches is too costly due to the combinatorial structure of the problem. Thus, in order to motivate incorporating the cardinality constraints into the VQA framework, we propose a simple heuristic algorithm, which we call Algorithm 1, for solving \eqref{eq:ccopt} and demonstrate its potential by applying it to Model 2.

Suppose $\mathcal{I} = \{1, 2, \dots, N_\lambda\}$ is the set of all gates in a PQC, and $I^0 \subset \mathcal I$ is an initial gate set given at the beginning with $\vert I^0 \vert = \hat N_\lambda$. For example, $I^0 = \{1, 3, 8, 14\}$ means that the gates with parameters $\lambda_1$, $\lambda_3$, $\lambda_8$, and $\lambda_{14}$ are present in a chosen PQC, while the remaining gates are removed, or equivalently, $\lambda_j = 0$ for all $j \notin I^0$. Then, at each time step $l$, the index set $I^l$ is obtained from $I^{l - 1}$ by making two decisions, namely,
\begin{enumerate}
    \item Decision 1: remove the $j$-th gate from $I^{l - 1}$.
    \item Decision 2: add the $k$-th gate to $I^{l - 1}\setminus\{j\}$, such that $k \in (\mathcal I \setminus I^{l - 1}) \cup \{j\}$.
\end{enumerate}
Thus, at each time step, Algorithm 1 replaces at most one gate while keeping the overall number of gates at $\hat N_\lambda$. One reason why the algorithm is heuristic is that allowing tuples of up to $\hat N_\lambda$ gates to be replaced, rather than only single gates, may yield better solutions. The upper bound on the number of gates, $\hat N_\lambda$, must be chosen before applying Algorithm 1. In the following experiments, its value is set empirically, although in principle it could also be minimized, leading to a multiobjective optimization problem in which the cardinality of $\mathbf\lambda$ is one of the objective functions.

We now discuss the implementation of decisions 1 and 2, beginning by defining the version of the VQA optimization problem \eqref{eq:discrete_weak_formulation_optimization} restricted to the gate set $I_F$:
\begin{equation}
    \label{eq:discrete_qwf_restricted}
    \begin{split}
        \min_{\lambda_0^l \in\mathbb R,\,\mathbf\lambda^l \in\mathbb R^{N_\lambda}} \quad & J(\lambda_0^l, \mathbf\lambda^l) \\
        \text{s.t.} \quad & \mathbf\lambda^l_j = 0 \quad \forall j\notin I_F
    \end{split}
\end{equation}
Solving the subproblem \eqref{eq:discrete_qwf_restricted} forces the parameters of gates not in $I_F$ to zero. Thus, it is equivalent to solving \eqref{eq:discrete_weak_formulation_optimization} using a PQC consisting only of gates in $I_F$.

A tempting heuristic for carrying out Decision 1 is to initialize $I^l \leftarrow I^{l - 1}$, solve the optimization problem \eqref{eq:discrete_qwf_restricted} with $I_F = I^l$, and remove the $j$-th gate corresponding to the variational parameter $\lambda_j$ with the smallest magnitude. However, variational parameters with small magnitudes can be critical to circuit function, a phenomenon called paradoxical importance \cite{Kang2026}, and the quantum geometry of PQCs should be taken into account when identifying redundant gates \cite{Haug2021}. Thus, we employ a more reliable yet computationally expensive heuristic,
\begin{enumerate}
    \item For each $i \in I^{l - 1}$, construct $I^l_i$ by removing the $i$-th gate from $I^{l - 1}$.
    \item Solve \eqref{eq:discrete_qwf_restricted} for each $I_F = I^l_i$ and record the corresponding cost $J^l_i$.
    \item Choose $j \in\arg\min_i J^l_i$.
\end{enumerate}
In other words, the heuristic removes the $j$-th gate if its removal has the least impact on the cost function and, as a consequence, on the solution quality of the PDE. The heuristic for Decision 2 can be formulated in a similar way, namely,
\begin{enumerate}
    \item For each $i \in \mathcal (I \setminus I^{l - 1}) \cup \{j\}$, construct $I^l_i$ by adding the $i$-th gate to $I^{l - 1} \setminus \{j\}$.
    \item Solve \eqref{eq:discrete_qwf_restricted} for each $I_F = I^l_i$ and record the corresponding cost $J^l_i$.
    \item Choose $k \in \arg\min_i J^l_i$.
\end{enumerate}
Analogously to heuristic 1, heuristic 2 adds the $k$-th gate if it provides the best value of the cost function among all candidate gates. Combining both heuristics is roughly akin to replacing the least important gate with the most important one. Note that $I^l$ may remain unchanged across time steps, i.e., $I^l = I^{l - 1}$, since Decision 2 and heuristic 2 allow for the readdition of the removed $j$-th gate. Unlike evolutionary pruning strategies, which rely on stochastic decisions, Algorithm 1 is fully deterministic and preserves a fixed cardinality. Consequently, its results are not affected by randomness.

We now investigate the performance of Algorithm 1 in numerical experiments by applying it to Model 2. The real-valued PQC used in all experiments is shown in Fig.~\ref{fig:pqc}. We employ the PQC for $n = 3$ and $n = 4$, with the details provided in Table \ref{tab:architectures_gate_sets}.
%------------------------------
\begin{table*}
    \centering
    \caption{PQC architectures for different numbers of qubits together with the corresponding gate sets. The quantities $d$, $N_\lambda$, and $\hat N_\lambda$ denote the number of layers, the number of variational parameters, and the reduced number of variational parameters, respectively, of the PQC. The initial gate set $I^0$ and the gates used indicate which gates of the PQC are selected before simulating the first time step.}
    \label{tab:architectures_gate_sets}
    \begin{tabular}{llllll}
        \hline\hline
        No. of qubits $\;$ & $d\;$ & $N_\lambda\;$ & $\hat N_\lambda\;$ & Initial gate set $I^0\;$ & Gates used $\;$ \\
        \hline
        \multirow{3}{*}{3} & \multirow{3}{*}{2} & \multirow{3}{*}{9} & \multirow{3}{*}{6} & A & 2, 3, 4, 5, 8, 9 \\
        & & & & B & 1, 2, 3, 4, 5, 8 \\
        & & & & C & 3, 4, 5, 6, 7, 9 \\
        \bottomrule
        \multirow{3}{*}{4} & \multirow{3}{*}{3} & \multirow{3}{*}{16} & \multirow{3}{*}{13} & A & 2, 4, 5, 6, 7, 8, 9, 10, 11, 12, 14, 15, 16 \\
        & & & & B & 1, 2, 3, 4, 5, 6, 7, 8, 9, 11, 12, 13, 14 \\
        & & & & C & 1, 3, 4, 5, 6, 7, 8, 9, 10, 12, 13, 14, 16 \\
        \hline\hline
    \end{tabular}
\end{table*}
%---------------------------
For each value of $n$, we select three gate sets, denoted by A, B, and C, as initial sets $I^0$, as listed in Table~\ref{tab:architectures_gate_sets}. The gate sets are selected such that gate sets A and B produce comparable results, whereas gate set C produces markedly worse results. The subproblem \eqref{eq:discrete_qwf_restricted} was solved using ideal state-vector simulations of the circuits and the BFGS algorithm, as in the previous sections.

\begin{figure}
    \centering
    \includegraphics[width=0.85\textwidth]{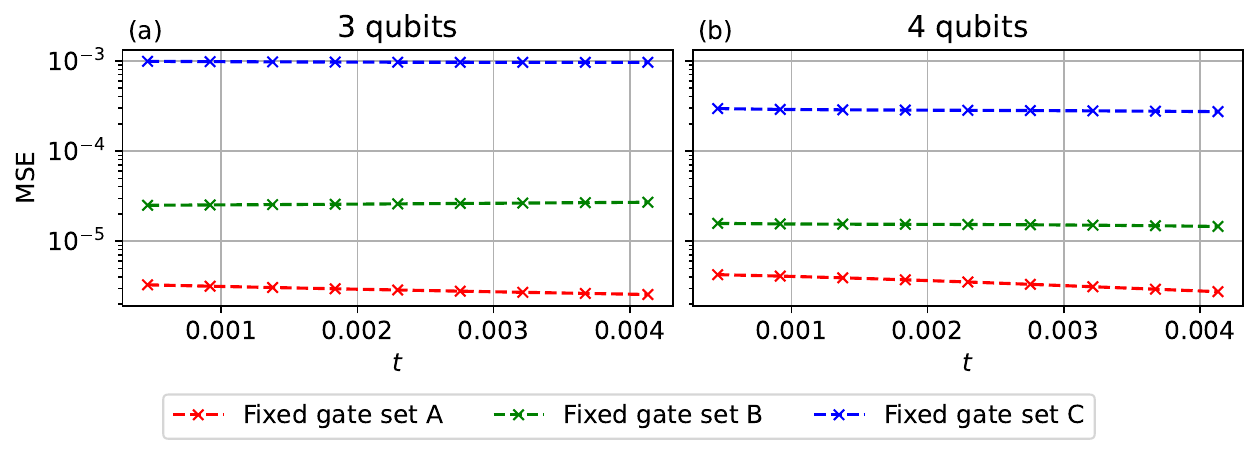}
    \caption{MSEs of the concentration profiles obtained using VQA with fixed gate sets, relative to the FDM solution, as a function of time $t$. (a) Number of qubits is $n = 3$ (8 grid points) and (b) $n = 4$ (16 grid points). The symbols indicate the discrete time steps.}
    \label{fig:ccopt_comparison_mse}
\end{figure}

\begin{figure}
    \centering
    \includegraphics[width=0.85\textwidth]{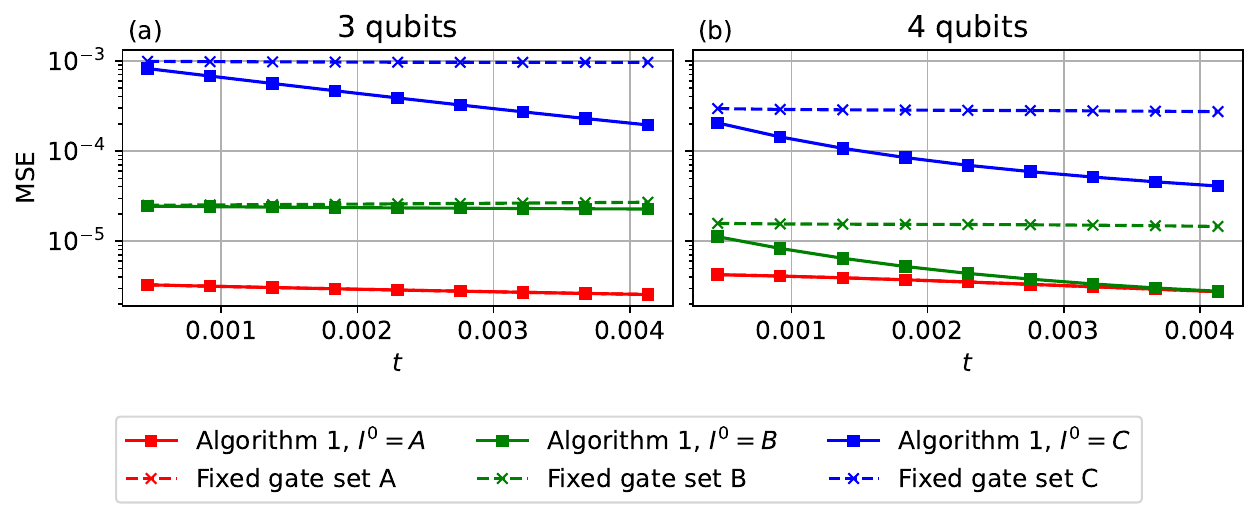}
    \caption{MSEs produced by fixed gate sets A, B, and C are compared with those produced by heuristically improved gate sets for (a) $n = 3$ qubits (8 grid points) and (b) $n = 4$ qubits (16 grid points). The MSEs measure the mean squared error relative to the FDM solution. The symbols indicate again the discrete time steps.}
    \label{fig:ccopt_simulation_mse}
\end{figure}

\begin{figure}[h]
    \centering
    \includegraphics[width=0.9\textwidth]{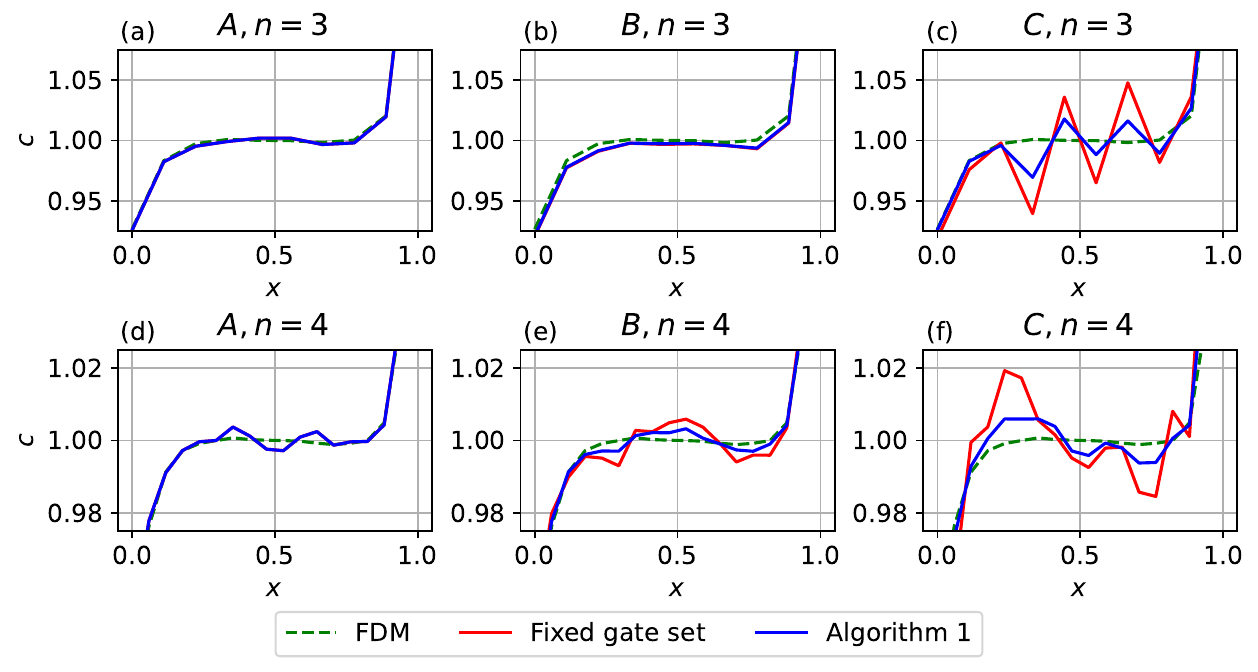}
    \caption{Comparison of the concentration profiles, which were obtained by FDM and VQA runs at fixed and heuristically improved gate sets. The time is $t = 4\times 10^{-3}$ for all runs. Panels (a--c) are for $n = 3$ qubits and (d--f) for $n = 4$ qubits.}
    \label{fig:ccopt_simulation_vs_comparison_vs_fdm}
\end{figure}

The MSEs between the concentration profiles obtained with the VQA using fixed gate sets A, B, and C and those obtained with the FDM are shown in Fig.~\ref{fig:ccopt_comparison_mse}.
%---------------------------
%---------------------------
Due to the computationally expensive nature of Algorithm 1, the number of time steps was limited to $M + 1 = 10$ in all experiments. Figure~\ref{fig:ccopt_simulation_mse} presents a comparison between using the fixed gate sets A, B, and C for all time steps and applying Algorithm 1 to the optimization problem \eqref{eq:ccopt}, starting with $I^0 \in \{A, B, C\}$.
%---------------------------
%---------------------------
The obtained results indicate that allowing a chosen gate set to be modified by Algorithm 1 at each time step does not worsen the quality of the solution and can even lead to better results. This observation is most pronounced for $n = 4$ qubits. When using gate set A, which yielded the lowest overall MSE when kept fixed, the algorithm did not improve the result. Figure~\ref{fig:ccopt_simulation_vs_comparison_vs_fdm} provides a comparison between the concentration profiles at $t = 4\times 10^{-3}$ obtained by the VQA with fixed and heuristically improved gate sets and those obtained with the FDM.
As can be seen, when using gate set A, both fixing the gate set and applying Algorithm 1 to it yield the same concentration profile. For $n = 3$ qubits, the benefit of using the algorithm is only observed when starting with gate set C, which was chosen to yield poor results to begin with. For $n = 4$ qubits, a slight benefit is already observed with gate set B, while no difference is observed with gate set A.

Table~\ref{tab:gate_sets} provides details on how the selected gate sets A, B, and C change when Algorithm 1 is applied.
\begin{table*}[h]
    \centering
    \caption{Results obtained using Algorithm 1. In the last column, $j \rightarrow k$ indicates that the $j$-th gate is replaced with the $k$-th gate, while $\#m$ indicates that the gate set remains unchanged for $m$ time steps.}
    \label{tab:gate_sets}
    \begin{tabular}{lllll}
        \hline\hline
        No. of qubits $\;$ & Initial gate set $\;$ & No. of unique sets $\;$ & No. set changes $\;$ & Changes in the gate set \\
        \hline
        \multirow{3}{*}{3} & A & 1 & 0 & $\#9$ \\
         & B & 2 & 1 & $1 \rightarrow 9$, $\#8$ \\
         & C & 2 & 1 & $3 \rightarrow 2$, $\#8$ \\
        \bottomrule
        \multirow{3}{*}{4} & A & 1 & 0 & $\#9$ \\
         & B & 2 & 2 & $7 \rightarrow 15$, $15 \rightarrow 7$, $\#7$ \\
         & C & 4 & 3 & $10 \rightarrow 15$, $\#1$, $3 \rightarrow 11$, $\#1$, $7 \rightarrow 10$, $\#4$ \\
        \hline\hline
    \end{tabular}
\end{table*}
The first four columns report the number of qubits, the initial gate set, the number of unique sets, and the number of set changes, while the last column presents the changes in the gate set itself. There, $j \rightarrow k$ indicates that the $j$-th gate was replaced with the $k$-th gate, and $\#m$ indicates that the set remained unchanged for $m$ time steps. For example, $\#2$, $3 \rightarrow 1$, $\#1$, $1 \rightarrow 3$ means that the gate set remained the same as $I^0$ for two time steps, then, at the third time step, gate 3 was replaced by gate 1; at the fourth time step, the set remained unchanged; and at the fifth time step, gate 1 was replaced by gate 3.

As can be seen, when using gate set A, the algorithm did not make any changes to the initial gate set $I^0 = A$. For $n = 3$ qubits, the changes were minimal overall and occurred only at the very beginning of the simulation. When using gate set B, the algorithm replaced gate 1 with gate 9, which effectively resulted in using gate set A for the remainder of the simulation. For $n = 4$ qubits, the changes were more pronounced, especially when using gate set C. In this case, changes to the gate set occurred not only at the very beginning but also throughout the simulation.

The fact that gate set A was not changed in any of the experiments can be attributed to the fact that Algorithm 1 affects only one degree of freedom at a time. In this setting, some initial gate sets, especially those that already yield reasonable results, might remain unchanged. Allowing not only changes of the form $j \rightarrow k$, but also $(j_1, j_2) \rightarrow (k_1, k_2)$ and up to $(j_1, j_2, \dots, j_{\hat N_\lambda}) \rightarrow (k_1, k_2, \dots, k_{\hat N_\lambda})$, may lead to vastly different results when gate sets such as A or B are used as initial gate sets. It is worth emphasizing that the proposed algorithm is not intended as a ready-to-use tool but rather serves as a motivation for connecting the more general field of cardinality-constrained optimization with quantum circuit optimization.

\begin{figure}[h]
    \centering
    \includegraphics[width=0.9\textwidth]{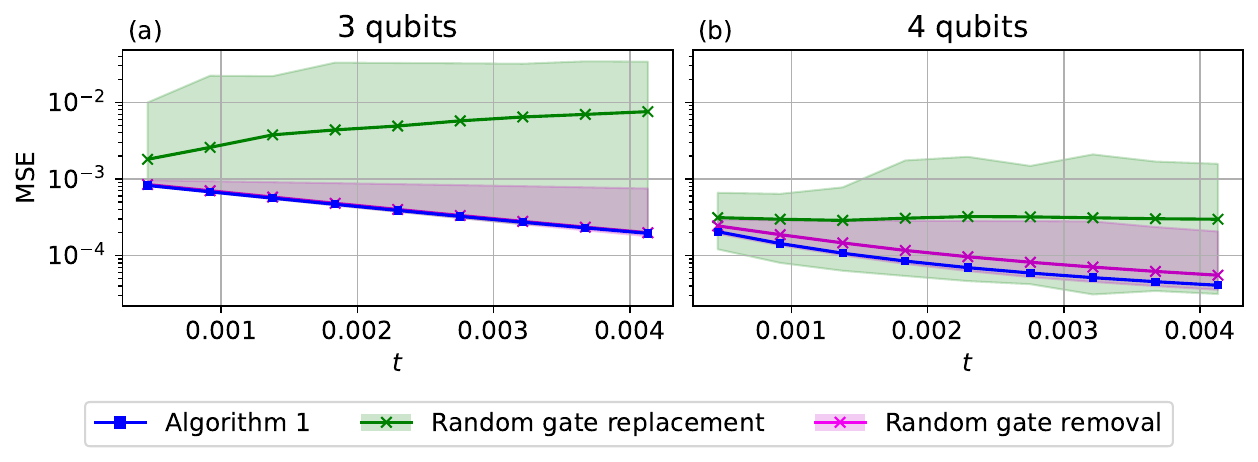}
    \caption{MSEs produced by Algorithm 1, random gate replacement and random gate removal for the $I^0 = C$ gate set. (a) The number of qubits is $n = 3$ (8 grid points) and (b) $n = 4$ (16 grid points). Solid lines indicate the average MSE across 200 runs, while the error bands indicate the minimum and maximum MSE values.}
    \label{fig:ccopt_simulation_random_mse}
\end{figure}

To gain more insight into the performance of Algorithm 1, we compare it with random gate replacement, in which the $j$-th and $k$-th gates are selected at random from the sets available at the $l$-th time step, and random gate removal, in which only the $j$-th gate is selected at random, while the $k$-th gate is selected according to heuristic 2. Figure~\ref{fig:ccopt_simulation_random_mse} shows the MSEs of the three approaches for $n \in \{3, 4\}$ qubits when $I^0 = C$. For random gate replacement and random gate removal, the average, pointwise minimum, and maximum MSE values across 200 runs are also shown.
The MSE produced by Algorithm 1 appears to perform better than random gate replacement and random gate removal, especially for $n = 3$ qubits. The fact that the MSE of Algorithm 1 is not bounded from above by the pointwise minimum MSE of random gate replacement could be attributed to the fact that both heuristics 1 and 2 rely on the value of the cost function at the optimum, $J^l_i$. Since this value is obtained by numerically solving the VQA problem \eqref{eq:discrete_qwf_restricted} using an iterative optimization algorithm with a finite number of iterations, rather than being obtained analytically, suboptimal solutions of $\arg \min_i J^l_i$ may appear optimal, thus leading to decisions 1 and 2 being suboptimal. Thus, the heuristic nature of Algorithm 1 is caused among others by the numerical approximation of $J^l_i$.

\section{Conclusions}
\label{sec:conclusions}

The objective of this work is to investigate diffusive ion transport across a three-layer anion exchange membrane (AEM) and simulate the process using a variational quantum algorithm (VQA). This work extends the previous study \cite{Gubaev2026} by introducing a diffusion coefficient that depends nonlinearly on the water concentration in the membrane. This modification brings the model closer to the underlying physics and chemistry of the membrane. The anion transport problem is formulated as a time-dependent linear and one-dimensional diffusion problem with a diffusion coefficient being a quadratic function of the water concentration and inhomogeneous Neumann boundary conditions. A second topic of this work was to investigate whether VQAs can benefit from limiting the number of quantum gates in the parametric quantum circuit by extending the variational optimization problem to include a cardinality constraint.

The quantum algorithm for solving the partial differential equation (PDE) is a VQA based on the weak formulation. The methodology described in this work follows the approaches presented in \cite{bengoechea2025towards} and \cite{over2025boundary}, with several problem-specific modifications that had to be implemented. In particular, unlike the previous study \cite{Gubaev2026}, no additional boundary treatment is required, since the boundary terms in the VQA cost function can be eliminated by modifying the water concentration. We investigated the performance of the algorithm under ideal state-vector simulations using $N \in \{ 8, 16, 32\}$ grid points, corresponding to 3, 4, and 5 data qubits, respectively. We compared the MSEs between the VQA solutions and the analytical solution with those obtained using a finite difference method. The results showed that the VQA performed comparably well to the finite difference scheme, supporting the proposed methodology. Moreover, we conducted shot-based simulations for the case of 3 data qubits using four optimization algorithms: CMA-ES, BOBYQA, NOMAD, and StoMADS. The resulting MSEs for shot-based VQA and classical finite difference scheme solutions show that shot-based simulations are applicable to the proposed algorithm, with the deviation from the classical solution decreasing as the number of shots increases.

Structure optimization of parameterized quantum circuits (PQCs) is a recognized subfield of quantum computing that offers various approaches for removing redundant or unimportant gates from a PQC. In this work, we investigated whether cardinality-constrained optimization can be beneficial for this task. To this end, we formulated a single-time-step cardinality-constrained VQA optimization problem and proposed a heuristic algorithm to be applied to it. The heuristic algorithm is not intended as a practical tool for PQC structure optimization but rather serves to establish a connection between cardinality-constrained optimization and VQAs. We compared the performance of fixed and heuristically improved gate sets by measuring the MSE between the corresponding VQA solutions and the FDM solution. The results suggest that applying the heuristic algorithm does not hinder VQA performance and can even improve it when the initially chosen gate set exhibits poor performance. Since the heuristic algorithm allows only one heuristically determined gate to be replaced at a time, more general heuristics or dedicated solvers for cardinality-constrained problems may produce markedly better results. This highlights the potential of using tools from the field of cardinality-constrained optimization for the structure optimization of PQCs.

The present work can be extended by further refining the physical model of ion transport within the membrane. Specifically, the water concentration is affected by the hydroxide-ion concentration and is itself governed by another PDE. This leads to a system of fully coupled nonlinear PDEs, which motivates a further extension step of the present framework. Furthermore, the water concentration-dependent diffusion coefficient $D(c_w)$ can be computed for specific membranes from machine learning interatomic potential (MLIP)-based molecular dynamics (MD) simulations \cite{Haenseroth2026}, enabling membrane-specific continuum models without costly experiments. Finally, further investigations into cardinality-constrained optimization are necessary to provide a clearer and more robust motivation for its use in the structure optimization of PQCs.

\section*{Acknowledgments}
The work of T. G. is funded by the European Union (ERC, MesoComp, 101052786). Views and opinions expressed are, however, those of the authors only and do not necessarily reflect those of the European Union or the European Research Council. The work benefited from helpful discussions with Sachin S. Bharadwaj, Sergio Bengoechea, Paul Over, Thomas Rung, and Katepalli R. Sreenivasan.

\subsection*{Author contributions}
All authors designed the research. T.G. developed the simulation model, carried out the quantum simulations, and analysed the results. All authors discussed these results and wrote the manuscript together. 

\subsection*{Financial disclosure}

None reported.

\subsection*{Conflict of interest}

The authors declare no potential conflict of interests.

%\section*{Supporting information}
%The following supporting information is available as part of the online article.

\appendix

\section{Derivation of the steady state solution}
\label{app:steady_state}

This appendix provides details on the derivation of the steady-state analytical solution. To obtain $c_{s,j}(x)$, one has to carry out the following integration:
\begin{equation*}
    c_{s,j}(x) = J_{s,j} \int \frac{dx}{D(c_{w,j}(x))} + b_{s,j}\,.
\end{equation*}
If $a_{w,j} \neq 0$, one can let $u = c_{w,j}(x)$ and use the u-substitution:
\begin{equation}
    \label{eq:app_c_sj_with_int}
    c_{s,j}(x) = \frac{J_{s,j}}{a_{w,j}} \int \frac{du}{D(u)} + b_{s,j}\,.
\end{equation}
Since $D(c)$ can be factorized as
\begin{equation*}
    D(c) = a_{D,2}(c - r_1)(c - r_2)\quad\text{with}\quad r_{1,2} = \frac{-a_{D,1} \pm \sqrt{\Delta}}{2a_{D,2}}\quad\text{and}\quad \Delta = a_{D,1}^2 - 4a_{D,2}a_{D,0}\,,
\end{equation*}
one can apply partial fraction decomposition to $1 / D(c)$:
\begin{equation*}
    \frac{1}{D(c)} = \frac{1}{\sqrt{\Delta}}\left(\frac{1}{c - r_1} - \frac{1}{c - r_2}\right)\\
\end{equation*}
Therefore, the integral becomes
\begin{equation}
    \label{eq:app_c_sj_int}
    \begin{split}
        \int \frac{du}{D(u)} &= \frac{1}{\sqrt{\Delta}}\ln\left\vert\frac{u - r_1}{u - r_2}\right\vert\,.
    \end{split}
\end{equation}
Substituting $u = c_{w,j}(x)$ into Eq.~\eqref{eq:app_c_sj_int} and substituting the result into Eq.~\eqref{eq:app_c_sj_with_int} yields Eq.~\eqref{eq:c_sj_neq0}. If $a_{w,j} = 0$, the diffusion coefficient $D(c_{w,j}(x))$ becomes a constant. Therefore, one immediately arrives at Eq.~\eqref{eq:c_sj_eq0}. The mass conservation equation \eqref{eq:mass_conservation} is expanded as
\begin{equation}
    \label{eq:app_mass_conservation}
    \begin{split}
        \underbrace{\int_{\tilde{x}_0}^{\tilde{x}_m}c_0(x)dx}_{I_0\vert_{\tilde{x}_0}^{\tilde{x}_m}} %&=  \int_{\tilde{x}_0}^{\tilde{x}_m}c_s(x)dx\\
        %&= \sum_{j = 1}^m \int_{\tilde{x}_{j - 1}}^{\tilde{x}_j} c_{s,j}(x)dx\\
        &= \sum_{j = 1}^m \underbrace{\int_{\tilde{x}_{j - 1}}^{\tilde{x}_j} \tilde{c}_{s,j}(x)dx}_{\tilde{I}_j\vert_{\tilde{x}_{j - 1}}^{\tilde{x}_j}} + \underbrace{\sum_{j = 1}^m (\tilde{x}_j - \tilde{x}_{j - 1}) b_{s,j}}_{\tilde\sigma}\,.
    \end{split}
\end{equation}
The definite integrals in \eqref{eq:app_mass_conservation} are evaluated using the Newton-Leibniz formula, and thus they are constants. Let us consider the underlying indefinite integrals. When $c_0(x) = c_0 = \text{const}$, the indefinite integral $I_0(x)$ is given by
\begin{equation*}
    I_0(x) = c_0x\,.
\end{equation*}
The indefinite integral $\tilde{I}_j(x)$, when $a_{w,j} \neq 0$, is given by
\begin{equation*}
    \tilde{I}_j(x) = \frac{J_{s,j}}{a_{w,j}\sqrt{\Delta}}\int\ln\left\lvert\frac{c_{w,j}(x) - r_1}{c_{w,j}(x) - r_2}\right\rvert dx\,.
\end{equation*}
Let $u = c_{w,j}(x)$, which results in
\begin{equation*}
    \begin{split}
        \tilde{I}_j(x) %&= \frac{J_{s,j}}{a_{w,j}^2\sqrt{\Delta}}\int\ln\left\lvert\frac{u - r_1}{u - r_2}\right\rvert du\\
        &= \frac{J_{s,j}}{a_{w,j}^2\sqrt{\Delta}}\Bigg(\underbrace{\int \ln\vert u - r_1\vert d(u - r_1)}_{\hat I_j(u; r_1)} - \underbrace{\int \ln\vert u - r_2\vert d(u - r_2)}_{\hat I_j(u; r_2)}\Bigg)\,,\\
    \end{split}
\end{equation*}
where the newly introduced indefinite integral $\hat{I}_j(u; r)$ is given by
\begin{equation*}
    \begin{split}
        \hat{I}_j(u; r) &= (u - r)\ln\vert u - r \vert - (u - r)
    \end{split}\,.
\end{equation*}
If $a_{w,j} = 0$, the indefinite integral $\tilde{I}_j(x)$ is given by
\begin{equation*}
    \begin{split}
        \tilde{I}_j(x) &= \frac{J_{s,j}}{2D(c_{w,j}(x))} x^2
    \end{split}\,.
\end{equation*}
Now, let us consider the sum $\tilde\sigma$. Substituting Eq.~\eqref{eq:b_sj} into the sum $\sigma$ yields
\begin{equation*}
    \begin{split}
        \tilde\sigma &= b_{s,1}\sum_{j = 1}^m (\tilde{x}_j - \tilde{x}_{j - 1}) + \sum_{j = 1}^m \left((\tilde{x}_j - \tilde{x}_{j - 1})\sum_{k = 1}^{j - 1}(\tilde{c}_{s,k}(\tilde{x}_k) - \tilde{c}_{s,k + 1}(\tilde{x}_k))\right)\,,
    \end{split}
\end{equation*}
which, due to the presence of telescopic sums, simplifies to
\begin{equation*}
    \begin{split}
        \tilde\sigma &= (\tilde{x}_m - \tilde{x}_0)b_{s,1} + \sum_{j = 1}^{m - 1}(\tilde{x}_m - \tilde{x}_j)(\tilde{c}_{s,j}(\tilde{x}_j) - \tilde{c}_{s,j + 1}(\tilde{x}_j))\,.
    \end{split}
\end{equation*}
Substituting the obtained expressions into Eq.~\eqref{eq:app_mass_conservation} yields
\begin{equation*}
    \begin{split}
        I_0\vert_{\tilde{x}_0}^{\tilde{x}_m} &= \sum_{j = 1}^m \tilde{I}_j\vert_{\tilde{x}_{j - 1}}^{\tilde{x}_j} + (\tilde{x}_m - \tilde{x}_0)b_{s,1} + \sum_{j = 1}^{m - 1}(\tilde{x}_m - \tilde{x}_j)(\tilde{c}_{s,j}(\tilde{x}_j) - \tilde{c}_{s,j + 1}(\tilde{x}_j))\,,
    \end{split}
\end{equation*}
from which Eq.~\eqref{eq:b_s1} immediately follows.

\section{Derivation of the VQA cost function}
\label{app:vqa}

\subsection{Weak formulation}
\label{app:vqa_weak_formulation}
The system of ODEs \eqref{eq:semi_discrete_diffusion_equation} admits the weak formulation
\begin{equation}
    \label{eq:app_weak_formulation}
    \frac{1}{\Delta t}\int_\Omega v^lc^ldx - \int_\Omega v^l\frac{d}{dx}\left(D(c_w(x))\frac{dc^l}{dx}\right)dx = \frac{1}{\Delta t}\int_\Omega v^lc^{l - 1}dx\,,
\end{equation}
for all test functions $v^l \in V$. Since it should eventually be transformed into a finite-dimensional optimization problem, the weak formulation should be split into a positive-definite symmetric bilinear form and a linear form first. So far, the integral involving the diffusion operator prevents doing so, and it should be decomposed into symmetric and asymmetric parts. To do so, this integral is integrated by parts:
\begin{equation*}
    \begin{split}
        \int_\Omega v^l\frac{d}{dx}\left(D(c_w(x))\frac{dc^l}{dx}\right)dx &= v^l(x)D(c_w(x))\frac{dc}{dx}\bigg\vert_{\partial\Omega} - \underbrace{\int_\Omega D(c_w(x))\frac{dv^l}{dx}\frac{dc}{dx}dx}_{\text{s.b.f.}} \\
        &= v^l(L)D(c_w(L))\frac{dc^l}{dx}\bigg\vert_{x = L} - v(0)D(c_w(0))\frac{dc^l}{dx}\bigg\vert_{x = 0} - \text{s.b.f.} \\
        &= \underbrace{\beta_Lv^l(L) - \beta_0v^l(0)}_\text{correction} - \text{s.b.f.}\,,
    \end{split}
\end{equation*}
where we used the inhomogeneous Neumann boundary conditions \eqref{eq:pde_bc}. The integration by parts reveals that this integral consists of correction terms and a symmetric bilinear form (s.b.f.). This fact is used to decompose the integral explicitly in terms of its symmetric and asymmetric parts while preserving the conservative form of the diffusion operator as
\begin{equation*}
    \int_\Omega v^l\frac{d}{dx}\left(D(c_w(x))\frac{dc^l}{dx}\right)dx = \underbrace{\int_\Omega v^l\frac{d}{dx}\left(D(c_w(x))\frac{dc^l}{dx}\right)dx + \beta_0v^l(0) - \beta_Lv^l(L)}_\text{s.b.f.} + \underbrace{\beta_Lv^l(L) - \beta_0v^l(0)}_\text{correction}\,.
\end{equation*}
Substituting this expression into \eqref{eq:app_weak_formulation} and moving the correction terms to the right-hand side results in a weak formulation expressed explicitly in terms of its bilinear form $a(v^l, c^l)$ and linear form $f(v^l)$:
\begin{equation*}
    \underbrace{\frac{1}{\Delta t}\int_\Omega v^lc^ldx - \int_\Omega v^l\frac{d}{dx}\left(D(c_w(x))\frac{dc^l}{dx}\right)dx - \beta_0v^l(0) + \beta_Lv^l(L)}_{a(v^l, c^l)} = \underbrace{\frac{1}{\Delta t}\int_\Omega v^lc^{l - 1}dx - \beta_0v^l(0) + \beta_Lv^l(L)}_{f(v^l)}\,.
\end{equation*}

\subsection{Finite-dimensional optimization problem}
\label{app:vqa_cost_function}
The infinite-dimensional optimization problem \eqref{eq:weak_formulation_optimization} is discretized by introducing discrete concentration fields $c^l_j$ and $c_w(x_j)$ and approximating integrals in $a(c^l, c^l)$ and $f(c^l)$ using the midpoint rule:
\begin{equation*}
    %\label{eq:app_discrete_weak_formulation_optimization}
    J(c^l) = \frac{\Delta x}{2 \Delta t}\sum_{j = 1}^N [c^l_j]^2
     - \frac{\Delta x}{2}\underbrace{\sum_{j = 1}^N c^l_j\left[\frac{d}{dx}\left(D(c_w(x))\frac{dc^l}{dx}\right)\right]\Bigg\rvert_{x = x_j}}_{\Sigma_D} - \frac{\Delta x}{\Delta t}\underbrace{\sum_{j = 1}^N c^{l - 1}_jc^l_j}_{S_0} + \underbrace{\frac{1}{2}\beta_0c^l_0 - \frac{1}{2}\beta_Lc^l_{N + 1}}_{\Sigma_\beta}\,.
\end{equation*}
We approximate the spatially-dependent diffusion operator in the sum $\Sigma_D$ by approximating the outer and inner spatial derivatives using backward and forward finite differences, respectively:
\begin{equation*}
    \begin{split}
        \Sigma_D &= \frac{1}{\Delta x}\sum_{j = 1}^N c^l_j\left[D(c_w(x_j))\frac{\partial c^l}{\partial x}\bigg\vert_{x = x_j} - D(c_w(x_{j - 1}))\frac{\partial c^l}{\partial x}\bigg\vert_{x = x_{j - 1}}\right] \\
        &= \frac{1}{\Delta x^2}\sum_{j = 1}^N c^l_j\left[D(c_w(x_j))c^l_{j + 1} - D(c_w(x_j))c^l_j - D(c_w(x_{j - 1}))c^l_j + D(c_w(x_{j - 1}))c^l_{j - 1}\right] \\
        &= \frac{1}{\Delta x^2}\left[\underbrace{\sum_{j = 1}^N c^l_j D(c_w(x_j))c^l_{j + 1}}_{\Sigma_1} -\underbrace{\sum_{j = 1}^N c^l_j D(c_w(x_j))c^l_j}_{S_2} - \underbrace{\sum_{j = 1}^N c^l_j D(c_w(x_{j - 1}))c^l_j}_{\Sigma_3} + \underbrace{\sum_{j = 1}^N c^l_j D(c_w(x_{j - 1}))c^l_{j - 1}}_{\Sigma_4}\right] \,.
    \end{split}
\end{equation*}
The sums $\Sigma_1$, $\Sigma_3$ and $\Sigma_4$ are nontrivial as they are nonperiodic and involve $c_j$ and $c_w(x_j)$ at boundary points $j = 0$ and $j = N + 1$. We rewrite these sums in terms of periodic sums and corrective terms while using first-order approximations of the inhomogeneous Neumann boundary conditions \eqref{eq:fdm_c_0_neumann} and \eqref{eq:fdm_c_Np1_neumann} to express $c^l_0$ and $c^l_{N + 1}$. Thus, the sum $\Sigma_1$ is expressed in terms of the periodic sum $S_1$ and corrective terms:
\begin{equation*}
    \begin{split}
        \Sigma_1 &= \sum_{j = 1}^N c^l_j D(c_w(x_j))c^l_{j + 1} = c^l_ND(c_w(x_N))c^l_{N + 1} + \sum_{j = 1}^{N - 1} c^l_j D(c_w(x_j))c^l_{j + 1} \\
        &= \underbrace{\left[c^l_ND(c_w(x_N))c^l_1 + \sum_{j = 1}^{N - 1} c^l_j D(c_w(x_j))c^l_{j + 1}\right]}_{S_1} - c^l_ND(c_w(x_N))c^l_1 + c^l_ND(c_w(x_N))c^l_N + \beta_Lc^l_N\Delta x \\
        &= S_1 - c^l_ND(c_w(x_N))c^l_1 + c^l_ND(c_w(x_N))c^l_N + \beta_Lc^l_N\Delta x \,.
    \end{split}
\end{equation*}
Analogously, the sum $\Sigma_3$ is expressed in terms of the periodic sum $S_3$ and corrective terms:
\begin{equation*}
    \begin{split}
        \Sigma_3 &= \sum_{j = 1}^N c^l_j D(c_w(x_{j - 1}))c^l_j = \sum_{j = 0}^{N - 1} c^l_{j + 1} D(c_w(x_j))c^l_{j + 1} = c^l_1D(c_w(x_0))c^l_1 + \sum_{j = 1}^{N - 1} c^l_{j + 1} D(c_w(x_j))c^l_{j + 1} \\
        &= \underbrace{\left[c^l_1D(c_w(x_N))c^l_1 + \sum_{j = 1}^{N - 1} c^l_{j + 1} D(c_w(x_j))c^l_{j + 1}\right]}_{S_3} - c^l_1D(c_w(x_N))c^l_1 + c^l_1D(c_w(x_0))c^l_1 \\
        &= S_3 - c^l_1D(c_w(x_N))c^l_1 + c^l_1D(c_w(x_0))c^l_1 \,.
    \end{split}
\end{equation*}
The last sum $\Sigma_4$ is similar to $\Sigma_1$ and will be combined with it through the periodic sum $S_1$:
\begin{equation*}
    \begin{split}
        \Sigma_4 &= \sum_{j = 1}^N \tilde{c}^l_j D(c_w(x_{j - 1}))c^l_{j - 1} = \sum_{j = 0}^{N - 1} \tilde{c}^l_j D(c_w(x_j))c^l_{j + 1} = c^l_1D(c_w(x_0))c^l_0 + \sum_{j = 1}^{N - 1} c^l_jD(c_w(x_j))c^l_{j + 1} \\
        &= \underbrace{\left[c^l_ND(c_w(x_N))c^l_1 + \sum_{j = 1}^{N - 1} c^l_j D(c_w(x_j))c^l_{j + 1}\right]}_{S_1} - c^l_ND(c_w(x_N))c^l_1 + c^l_1D(c_w(x_0))c^l_1 - \beta_0c^l_1\Delta x \\
        &= S_1 - c^l_ND(c_w(x_N))c^l_1 + c^l_1D(c_w(x_0))c^l_1 - \beta_0c^l_1\Delta x \,.
    \end{split}
\end{equation*}
Since $D(c_w(x))$ is a polynomial in $c_w(x)$, we further expand the sums $S_1$, $S_2$ and $S_3$ using sums $S_{1k}$, $S_{2k}$ and $S_{3k}$, containing $c_w(x_j)$ raised to the power of $k$:
\begin{align*}
    S_1 &= \sum_{k = 0}^2a_{D,k}\underbrace{\left[c^l_Nc_w^k(x_N)c^l_1 + \sum_{j = 1}^{N - 1} c^l_j c_w^k(x_j)c^l_{j + 1}\right]}_{S_{1k}} &= \sum_{k = 0}^2a_{D,k}S_{1k} \,, \\
    S_2 &= \sum_{k = 0}^2a_{D,k}\underbrace{\left[\sum_{j = 1}^N c^l_j c_w^k(x_j)c^l_j\right]}_{S_{2k}} &= \sum_{k = 0}^2a_{D,k}S_{2k}  \,, \\
    S_3 &= \sum_{k = 0}^2a_{D,k}\underbrace{\left[c^l_1c_w^k(x_N)c^l_1 + \sum_{j = 1}^{N - 1} c^l_{j + 1} c_w^k(x_j)c^l_{j + 1}\right]}_{S_{3k}} &= \sum_{k = 0}^2a_{D,k}S_{3k} \,.
\end{align*}
The sum $\Sigma_D$ is, therefore, decomposed in terms of periodic sums $S_{1k}$, $S_{2k}$, and $S_{3k}$ which can be evaluated using circuits in Figs.~\ref{fig:quantum_circuits_1}, \ref{fig:quantum_circuits_2} and correction terms. The sum $\Sigma_\beta$ is rewritten as follows, by handling boundary concentrations $c_0^l$ and $c_{N + 1}^l$ analogously to, e.g., $\Sigma_1$:
\begin{align*}
    \Sigma_\beta = \frac{1}{2}\beta_0c^l_0 - \frac{1}{2}\beta_Lc^l_{N + 1} = \frac{1}{2}\underbrace{\left(\beta_0c^l_1 - \beta_Lc^l_N\right)}_{S_\beta} \underbrace{-\frac{\beta_0^2\Delta x}{2D(c_w(x_0))} - \frac{\beta_L^2\Delta x}{2D(c_w(x_{N + 1}))}}_\text{= const} \,.
\end{align*}
Notice that the last two terms are independent of $c_j^l$ and are thus constants that will be omitted from the cost function. We further rewrite the sum $S_\beta$ as the scalar product of two vectors to make it more compatible with the VQA paradigm:
\begin{equation*}
    S_\beta = \sum_{j = 1}^N \alpha_j c_j^l\,,
\end{equation*}
with $\alpha = [\beta_0, 0, \dots, 0, -\beta_L]^T \in\mathbb R^N$. Finally, combining all sums results in the cost function
\begin{equation}
    \label{eq:app_cwf_cost_full_1}
    \begin{split}
        J(c^l) = \frac{\Delta x}{2 \Delta t}\sum_{j = 1}^N[c_j^l]^2 &- \sum_{k = 0}^2 \frac{a_{D,k}}{\Delta x}S_{1k} + \sum_{k = 0}^2 \frac{a_{D,k}}{2\Delta x}S_{2k} + \sum_{k = 0}^2\frac{a_{D,k}}{2\Delta x}S_{3k} \\
        &+ \sum_{k = 0}^2\frac{a_{D,k}}{\Delta x}c^l_N c_w^k(x_N) c^l_1 - \sum_{k = 0}^2\frac{a_{D,k}}{2\Delta x}c^l_N c_w^k(x_N) c^l_N - \sum_{k = 0}^2\frac{a_{D,k}}{2\Delta x}c^l_1 c_w^k(x_N) c^l_1 \\
        &- \frac{\Delta x}{\Delta t}S_0 + S_\beta \,.
    \end{split}
\end{equation}
The cost function \eqref{eq:app_cwf_cost_full_1} can be considerably simplified at the expense of slightly modifying $c_w(x_j)$. First, we observe that all correction terms involving $c_w(x_N)$ cancel when combined with $S_{1k}$, $S_{2k}$ and $S_{3k}$. This means that $c_w(x_N)$ can be chosen arbitrarily. Thus, setting $c_w(x_N) = 0$ eliminates all correction terms. To this end, we rewrite the sums $S_{1k}$, $S_{2k}$ and $S_{3k}$ as follows:
\begin{align*}
    S_{1k} &= c^l_N\tilde e_N c_w^k(x_N) c^l_1 + \sum_{j = 1}^{N - 1} c^l_j\tilde e_j c_w^k(x_j) c^l_{j + 1} \,, \\
    S_{2k} &= \sum_{j = 1}^N c^l_j\tilde e_j c_w^k(x_j) c^l_j \,, \\
    S_{3k} &= c^l_1\tilde e_N c_w^k(x_N) c^l_1 + \sum_{j = 1}^{N - 1} c^l_{j + 1} \tilde e_j c_w^k(x_j) c^l_{j + 1} \,,
\end{align*}
where $\tilde e = [1, 1, \dots, 1, 0]^T \in \mathbb R^N$.
Therefore, the cost function with the new sums $S_{1k}$, $S_{2k}$ and $S_{3k}$ becomes
\begin{equation*}
    J(c^l) = \frac{\Delta x}{2 \Delta t}\sum_{j = 1}^N[c_j^l]^2 - \sum_{k = 0}^2 \frac{a_{D,k}}{\Delta x}S_{1k} + \sum_{k = 0}^2 \frac{a_{D,k}}{2\Delta x}S_{2k} + \sum_{k = 0}^2\frac{a_{D,k}}{2\Delta x}S_{3k} - \frac{\Delta x}{\Delta t}S_0 + S_\beta \,.
\end{equation*}

%\nocite{*}% Show all bib entries - both cited and uncited; comment this line to view only cited bib entries;
\bibliography{references.bib}

%\section*{Author Biography}

%\begin{biography}{\includegraphics[width=60pt,height=70pt,draft]{empty}}%{\textbf{Author Name.} This is sample author biography text.}
%\end{biography}

\end{document}